# Geometry-Consistent Multimodal Abdominal Image Registration with Structural-Prior-Guided Pre-alignment

Quanhai Bai[1,†], Lihui Wang[2,†], Kunheng Fan[2], Qing Lu[2], Mingzhi Chen[1*]

[1] Kunxijia, Shanghai 200120, China.

[2] Department of Radiology, Shanghai East Hospital, Tongji University School of Medicine, Shanghai 200120, China.

[†] These authors contributed equally to this work

[*] Corresponding author: Mingzhi Chen

Email: dexter@kunxijia.com(M. Chen), baiquanhai@kunxijia.com(Q. Bai),wlh15958379@163.com (L. Wang), fkh37690894@163.com (K. Fan), Drluqingsjtu@163.com(Q, Lu)

# Abstract

Multimodal medical image registration remains challenging because corresponding anatomical structures may exhibit substantially different intensity distributions and local appearances across imaging modalities. Intensity-based objectives and conventional voxel-wise features therefore struggle to establish reliable correspondences, whereas directly using segmentation masks for deformable registration may propagate segmentation errors into the estimated deformation field. To address these issues, we propose a two-stage multimodal deformable registration framework. First, organ probability maps are used as structural priors, and robust optimal transport combined with Hungarian assignment is employed to estimate a rigid transformation for anatomical pre-alignment. Second, a geometry-consistent representation is introduced to encode spatially traceable cross-modal anatomical information, enabling high-resolution residual deformation estimation within organ-centered regions of interest. Multi-scale supervision and deformation regularization are further applied to suppress folding and anatomically implausible deformations.

The proposed method was evaluated on an in-house paired CT–MR abdominal dataset and the public Learn2Reg dataset, and compared with representative learning-based registration methods. Experimental results showed that the proposed framework achieved more accurate organ and internal-lesion alignment while maintaining substantially improved deformation regularity. Qualitative comparisons further demonstrated that it better preserved organ boundaries and internal topological structures, reducing unnecessary bending, folding, and displacement within the registered organs. Moreover, the geometry and registration networks trained on the in-house liver dataset were directly transferred to multiple Learn2Reg organs without additional retraining, demonstrating favorable cross-organ generalization. These results indicate that combining structural-prior-driven rigid initialization with geometry-consistent representation improves registration accuracy, deformation plausibility, and generalization in multimodal abdominal image registration.

**Keywords:** Multimodal image registration; Geometry-consistent representation; Robust optimal transport; Anatomical priors; Deformation regularization; Cross-organ generalization.

# 1. Introduction

Multimodal medical image registration aims to establish spatial correspondences between the same anatomical structures acquired under different imaging conditions. Compared with mono-modal registration, the fundamental difficulty of this task lies not only in the deformation model itself, but also in the fact that different modalities observe the same underlying anatomy through distinct imaging mechanisms. For example, corresponding organs in computed tomography (CT) and magnetic resonance (MR) images often exhibit substantially different intensity distributions, boundary appearances, local textures, and tissue contrasts. Consequently, reliable correspondences are difficult to establish directly using intensity-consistency objectives or generic voxel-wise features. Moreover, in the presence of respiratory motion, variations in patient positioning, and local tissue deformation, modality-dependent appearance differences become coupled with genuine spatial misalignment, making multimodal deformable registration more susceptible to incorrect correspondences and anatomically implausible deformations. From a more fundamental perspective, multimodal registration should therefore not be regarded as the search for pointwise equality between two observed images. Instead, it seeks a spatial mapping between different observations of the same latent anatomical structure that is observationally consistent, geometrically plausible, and compatible with available structural priors.

Existing registration approaches can be broadly divided into two categories. The first comprises conventional methods based on mutual information, normalized cross-correlation, statistical similarity measures, and variational optimization. These methods are generally interpretable, but often require sufficiently accurate initialization in multimodal settings and may converge to local optima in the presence of large pose discrepancies or complex local deformations. The second category consists of learning-based registration methods, which have developed rapidly in recent years. These methods employ convolutional neural networks, Transformers, or other deep architectures to directly predict deformation fields and typically offer substantial advantages in inference efficiency. However, for multimodal registration, estimating deformation fields solely from the original images or generic deep features still presents several important limitations.

First, substantial appearance differences across modalities make it difficult for generic features to naturally form a unified and stable representation space. If the extracted features predominantly encode modality-dependent intensity, texture, or local contrast, feature similarity may not correspond to genuine anatomical correspondence. Second, to reduce computational complexity, many learning-based methods predict deformation fields in a low-resolution feature space and subsequently upsample them to the original image resolution. Although this strategy provides a large receptive field and improves computational efficiency, it may introduce unnecessary bending or local distortions around organ boundaries, elongated structures, and internal lesions. Third, segmentation masks and organ-centered regions of interest (ROIs) provide strong structural priors, but are generally not sufficiently accurate to serve as dense registration targets. Directly using imperfect masks as the primary basis for deformable registration may propagate segmentation errors into the estimated deformation field, leading to abnormal deformations at organ boundaries or within internal anatomical regions. Therefore, obtaining stable initialization, reliable cross-modal correspondence, and geometrically plausible local refinement remains challenging when multimodal appearance differences are substantial, structural priors are imperfect, and high-resolution deformation estimation is computationally demanding.

To address these challenges, we formulate multimodal medical image registration as a variational geometric problem defined over an admissible deformation space. Rather than treating registration as the maximization of image similarity alone, we seek an optimal spatial transformation that jointly satisfies multimodal observation consistency, geometric regularity of the deformation field, and constraints derived from structural priors and weak anatomical correspondences. Within this formulation, the observation-consistency term characterizes the comparability between the warped moving image and the fixed image at the image, feature, and structural levels. The geometric regularization terms constrain local folding, abnormal volume variation, and excessive bending of the deformation field. Structural priors provide organ probability maps, distribution-level matching, and weak anatomical correspondences when reliable dense correspondences are unavailable. Accordingly, the neural network is not regarded as an unconstrained black-box deformation predictor, but as a learned numerical solver for the underlying variational problem.

Based on this formulation, we propose a two-stage framework for multimodal medical image registration. In the first stage, segmentation-derived organ probability maps are used to construct structural priors. Robust optimal transport, Wasserstein barycentric mapping, and Hungarian assignment are then employed to establish weak anatomical correspondences and estimate a rigid transformation for coarse anatomical pre-alignment. This stage absorbs large global pose discrepancies and prevents the subsequent deformable registration network from incorrectly interpreting global misalignment as local non-rigid deformation. In the second stage, a geometry-consistent representation is constructed on the basis of the pre-aligned images to estimate a high-resolution residual deformation field. This representation encourages an approximate equivariant relationship between spatial transformations and feature extraction: when an image or anatomical structure undergoes a spatial transformation, its feature representation should undergo a corresponding transformation. In contrast to representations that pursue modality invariance alone, geometry-consistent representations are better suited to registration because they retain spatially traceable anatomical information rather than eliminating deformation-related information. Multi-scale observation constraints, deformation-field regularization, and structural-prior constraints are further incorporated during deformable refinement. These components enable accurate alignment of organ boundaries and local anatomical details while suppressing local folding, abnormal volume changes, and unnecessary internal deformation.

It should also be recognized that multimodal registration does not necessarily recover a unique ground-truth deformation field. When multimodal observations are incomplete, internal anatomical structures are weakly visible, or local correspondences are intrinsically ambiguous, multiple deformation fields may yield similar observation-consistency losses. Registration results should therefore be assessed within a set of geometrically admissible near-optimal solutions rather than solely according to a single overlap metric. Accordingly, our evaluation considers not only organ-level Dice scores, but also HD95, internal-lesion overlap and centroid displacement, and the proportion of non-positive Jacobian determinants. These complementary metrics characterize boundary alignment, internal anatomical correspondence, and deformation-field regularity, thereby reducing the risk of accepting solutions that achieve favorable organ overlap at the expense of anatomically unreasonable deformation within the organs.

The main contributions of this work are summarized as follows:

1. We formulate multimodal medical image registration as a two-stage variational-geometric framework that integrates structural-prior-driven rigid pre-alignment with geometry-consistent deformable refinement. By explicitly separating anatomy-level initialization from local residual deformation estimation, the proposed framework reduces the risk of incorrectly interpreting large global pose discrepancies as local non-rigid deformation.

2. We propose a geometry-consistent multimodal registration network that estimates high-resolution residual deformation fields from spatially traceable anatomical representations. Rather than relying solely on direct intensity similarity or segmentation-mask overlap, the proposed method preserves deformation-related spatial information across modalities and incorporates geometric regularization to suppress folding, excessive local distortion, and unnecessary deformation within the organs, thereby better preserving internal anatomical topology.

3. We evaluate the cross-dataset and cross-organ generalization of the proposed registration solver. The geometry-consistent representation and deformable registration networks trained on the in-house liver dataset are directly transferred to the Learn2Reg dataset without additional training, while only the segmentation model is retrained using unpaired Learn2Reg scans to generate organ probability maps. The transferred registration solver achieves competitive performance across multiple abdominal organs, demonstrating that the learned geometric representation generalizes beyond the training dataset and target organ.

# 2. Related Work

## 2.1 Classical and learning-based medical image registration

Medical image registration has traditionally been formulated as an optimization problem over a transformation space. Classical methods estimate a spatial transformation by minimizing an energy functional composed of an image similarity term and a deformation regularization term. For multimodal registration, mutual information became one of the most influential similarity criteria because it does not require direct intensity equality across modalities [1]. Free-form deformation models based on B-splines provide flexible parametric representations for non-rigid registration [2], while Demons-based methods formulate dense displacement estimation as an efficient diffusion-like matching process [3]. In parallel, large deformation diffeomorphic metric mapping and symmetric diffeomorphic registration established a more geometric view of registration by emphasizing smooth, invertible, and topology-preserving transformations [4], [5].

Although these optimization-based methods are interpretable and geometrically grounded, their performance in multimodal registration often depends on reliable similarity measures and appropriate initialization. When large pose differences, weak local correspondences, and modality-dependent appearance changes coexist, pairwise iterative optimization may converge to suboptimal solutions or become computationally expensive.

Learning-based registration methods address the efficiency limitation by training neural networks to predict deformation fields directly from image pairs. VoxelMorph is a representative framework that uses a convolutional network to estimate dense displacement fields and enables fast inference after training [7]. A subsequent probabilistic diffeomorphic extension introduced uncertainty modeling and transformation constraints into learning-based registration [8]. More recently, Transformer-based methods such as TransMorph improved long-range dependency modeling and global context aggregation for deformation estimation [9].

Despite these advances, multimodal deformable registration remains challenging. Directly predicting deformation fields from raw intensities or generic deep features may be unreliable because feature similarity across modalities does not necessarily indicate genuine anatomical correspondence. Moreover, many learning-based methods estimate deformation fields at a relatively low spatial resolution and subsequently upsample them to the original image space [7], [9]. Although this strategy improves computational efficiency and enlarges the effective receptive field, it may fail to adequately capture fine-scale spatial variations, leading to inaccurate or unnecessary local deformation near organ boundaries, internal lesions, and other weakly constrained anatomical regions. These limitations motivate a registration framework that combines robust anatomical initialization, spatially traceable geometry-consistent representations, and explicit geometric regularization of the deformation field.

## 2.2 Multimodal registration with learned and foundation features

To reduce the effect of modality-dependent appearance differences, recent studies have explored stronger feature representations and registration architectures for multimodal registration. One direction focuses on improving contextual modeling within the registration network. MambaMorph introduced a Mamba-based registration module and a fine-grained feature extractor for MR–CT deformable registration, enabling efficient long-range correspondence modeling and high-dimensional feature learning [10]. VMambaMorph further adapted visual state-space modeling and cross-scan mechanisms to three-dimensional volumetric registration through a hybrid VMamba–CNN architecture and recursive deformation refinement [11]. These studies indicate that stronger contextual modeling and feature extraction can improve multimodal correspondence estimation.

Another direction investigates general-purpose visual representations and foundation registration models. DINO demonstrated that self-supervised Vision Transformers can learn semantically meaningful and transferable representations [12], while DINOv2 further developed robust general-purpose visual features that transfer across image distributions and downstream tasks [13]. DINO-Reg employed frozen DINOv2 features for training-free multimodal medical image registration, demonstrating that features learned from natural images can provide useful semantic and structural cues for both rigid and deformable registration [14]. More broadly, uniGradICON introduced a foundation model for medical image registration, emphasizing cross-dataset performance and zero-shot generalization across acquisition protocols, anatomical regions, and imaging modalities [15]. FMIR combined a foundation-model-based feature encoder with a general registration head and channel regularization to improve both in-domain registration accuracy and out-of-domain robustness [16].

These studies reflect a broader transition from handcrafted multimodal similarity measures toward learned representation spaces. However, stronger or more modality-robust features alone do not fully resolve the registration problem. A representation used for dense registration should not only reduce modality-dependent appearance variation, but also retain spatially traceable anatomical information. More generally, a desirable registration estimator should preserve correspondence relationships under spatial transformations of its input images [18]. If a representation suppresses modality-specific appearance while discarding deformation-related spatial information, it may still be unsuitable for dense correspondence estimation. This distinction is particularly important for organ-centered multimodal registration, where local anatomical layout must be preserved while substantial cross-modality appearance discrepancies are tolerated.

## 2.3 Structural priors, weak correspondence, and instance-specific optimization

Anatomical priors are widely used to improve registration stability when image appearance is unreliable. Segmentation masks, organ probability maps, anatomical landmarks, surfaces, distance transforms, and keypoints provide structural information beyond raw intensity similarity. In organ-centered registration, these priors are particularly useful because they identify the anatomical region of interest and reduce interference from irrelevant background tissues.

However, directly using segmentation masks as the primary objective for deformable registration has important limitations. Masks mainly encode organ occupancy and boundary geometry, while providing limited information about internal anatomical correspondence. Consequently, a deformation field may achieve high organ-level overlap while still producing inaccurate displacement or distortion of lesions and other internal structures. This issue is particularly relevant in multimodal registration, where internal structures may be weakly visible or represented inconsistently across modalities.

Optimal transport provides a natural framework for modeling weak correspondences between anatomical distributions. Entropic regularization and Sinkhorn iterations make transport-based matching computationally tractable [19]. Wasserstein barycenters provide a geometrically meaningful notion of averaging multiple probability distributions [20], while barycentric projection can convert a soft transport plan into a deterministic pointwise mapping [21], [23]. Computational optimal transport has been extensively studied as a general framework for comparing and mapping probability distributions [21]. Because conventional OT can be highly sensitive to outliers, outlier-robust formulations have been developed to reduce the influence of contaminated or unmatched samples [22]. In point-cloud and shape registration, robust OT has further been used to establish reliable correspondences under partial overlap, noise, and anatomical deformation [23].

Another related line of research reduces dependence on task-specific training data through modality-independent descriptors and instance-specific optimization. MIND encodes local self-similarity rather than raw intensity values, making it suitable for multimodal deformable registration [6]. Search-MIND extends this direction through a training-free, coarse-to-fine framework that combines instance-specific global alignment with deformable refinement based on structural descriptors [17]. These methods demonstrate the value of modality-independent structural cues. However, their reliance on iterative test-time optimization results in different computational characteristics from feed-forward learned registration and may limit their suitability for applications requiring efficient high-resolution refinement.

## 2.4 Difference from existing methods

The proposed method differs from existing work in three main aspects.

First, unlike conventional learning-based approaches that learn a direct mapping from an input image pair to a spatial transformation or dense deformation field [7]–[9], our framework explicitly separates anatomy-level rigid pre-alignment from local deformable refinement. Organ probability maps are represented as anatomical distributions, and robust optimal transport, barycentric mapping, and Hungarian assignment are used to establish weak structural correspondences for rigid initialization. By reducing large global pose discrepancies before dense deformation estimation, this design prevents the deformable solver from incorrectly interpreting global misalignment as local non-rigid deformation.

Second, whereas recent studies have improved registration through state-space-model-based architectures [10], [11], general-purpose self-supervised visual representations [12]–[14], or foundation registration models [15], [16], our method explicitly constructs a geometry-consistent representation for multimodal deformable registration. The representation is designed to be both robust to modality-dependent appearance variation and spatially traceable under anatomical deformation. It therefore retains the geometric information required for high-resolution residual deformation estimation rather than pursuing modality invariance alone.

Third, rather than treating segmentation masks as dense correspondence targets, our framework uses structural priors only to define anatomical distributions, constrain the search space, and establish weak correspondences for rigid initialization. In contrast to descriptor-driven iterative registration and training-free instance-specific optimization [6], [17], the subsequent deformable stage employs a learned residual solver with explicit geometric regularization. This design enables efficient high-resolution refinement while suppressing folding, excessive local distortion, and unnecessary deformation of internal anatomical structures. Overall, the proposed method integrates structural-prior-guided coarse alignment, geometry-consistent representation learning, and regularized deformable refinement within a coherent two-stage registration framework.

# 3. Method

## 3.1 Overview

We propose a geometry-consistent multimodal deformable registration framework for aligning a source medical image with a target medical image under weak anatomical correspondence and modality-dependent appearance discrepancy. Given a source (moving) image $I_{\mathrm{s}}$ defined on $\Omega_{\mathrm{s}}$ and a target (fixed) image $I_t$ defined on $\Omega_{\mathrm{t}}$, the objective is to estimate an anatomically admissible deformation $\phi: \Omega_s \rightarrow \Omega_t$ that maps the source anatomy into the target coordinate system. The warped source image is denoted by $W(I_s; \phi)$, where $W$ represents the spatial warping operation induced by $\phi$. In practice, this warping is implemented by differentiable backward sampling, while $\phi$ itself is interpreted as the forward source-to-target deformation. The proposed framework is organized around the following variational objective:

$$\phi^* = arg \min_{\phi \in \mathcal{D}} \{ \mathcal{E}_{obs}(\phi) + \lambda \mathcal{R}_{geo}(\phi) + \gamma \mathcal{C}_{prior}(\phi) \} \tag{1}$$

where $\mathcal{D}$ denotes the feasible deformation space, $\mathcal{E}_{\text{obs}}$ measures multimodal observation consistency, $\mathcal{R}_{\text{geo}}$ imposes geometric regularity on the deformation field, $\mathcal{C}_{\text{prior}}$ introduces structure-level priors and weak correspondences. Their implementation in the proposed method is summarized in Table 1.

Table 1.

| Component | Implementation in the proposed method |
| --- | --- |
| $\mathcal{D}$ | Source-to-target deformation $\phi: \Omega_s \rightarrow \Omega_t$, represented by rigid initialization followed by residual dense deformation. |
| $\mathcal{E}_{\text{obs}}$ | Feature-level similarity in the geometry-consistent representation space, with optional image and mask-level auxiliary constraints. |
| $\mathcal{R}_{\text{geo}}$ | Smoothness, Jacobian-based folding/volume control, and Hessian/bending-energy regularization. |
| $\mathcal{C}_{\text{prior}}$ | Organ probability maps, robust OT-based weighting, WBM keypoint correspondence, and structure-prior-guided rigid prealignment. |
| solver | Two-stage network-based solver: structure-guided rigid prealignment followed by geometry-consistent residual deformable refinement. |

Following this formulation, the proposed framework contains two stages. A structure-prior-guided rigid prealignment module first estimates an anatomical initialization from organ probability maps and weak distributional correspondences. A geometry-consistent deformable registration network then predicts a residual dense deformation in a modality-robust and spatially traceable feature space. During training, deformation regularization is used to suppress folding, excessive local distortion, and implausible bending.

The network is therefore interpreted as a learned numerical solver for Eq. (1), constrained by observation consistency, structural priors, and geometric regularization. The final model is selected on the validation set by jointly considering organ-level alignment and deformation plausibility.

## 3.2 Geometry-consistent Observation term

The observation consistency term $\mathcal{E}_{\text{obs}}$ defines what should be matched between the warped source and target observations. Since multimodal images usually have different intensity distributions and local appearance patterns, direct intensity matching is unreliable. We therefore define the main observation term in a learned geometry-consistent feature space derived from segmentation features.

Let $\mathrm{E_s}$ and $\mathrm{E_t}$ denote the source and target segmentation feature extractors, and let $\mathrm{G_s}$ and $\mathrm{G_t}$ denote the corresponding geometry feature networks. Given the source image $\mathrm{I_s}$ and target image $\mathrm{I_t}$, the intermediate segmentation features are first extracted as:

$$F_s = E_s(I_s), \quad \mathrm{F}_t = E_t(I_t) \tag{2}$$

and are then projected into a spatially traceable representation space:

$$Z_s = G_s(\mathrm{F}_s), \quad Z_t = G_t(\mathrm{F}_t) \tag{3}$$

The key requirement is that the geometry feature representation should preserve spatial transformation behavior. For a spatial transformation T applied to the segmentation feature map F, the geometry feature network is encouraged to satisfy the approximate equivariance relation

$$G(T(F)) \approx T(G(F)) \tag{4}$$

This constraint is different from transformation invariance. For registration, the representation should not remove displacement-related information; instead, it should transform consistently with the underlying anatomy.

$$\mathcal{L}_{geo\text{-}feat} = \| G(T(F)) - T(G(F)) \| \tag{5}$$

Given the source-to-target deformatio $\phi$, the feature-level observation loss is defined as

$$\mathcal{E}_{feat} = \frac{1}{|\Omega_t|} \sum_{x \in \Omega_t} \omega(x) \rho(\mathcal{w}(Z_s; \phi)(x) - \mathrm{Z}_t(x)) \tag{6}$$

where $\mathcal{w}(\cdot; \phi)$ denotes spatial warping induced by $\phi$, $\omega(\mathrm{x})$ is a spatial weighting map derived from the organ probability map or ROI prior, and $\rho(\cdot)$ is a robust penalty such as $\mathrm{L}_1$, Charbonnier, or Huber loss. This term provides the main cross-modality matching signal.

The complete observation term is written as

$$\mathcal{E}_{obs}(\phi) = \mathcal{E}_{feat}(\phi) + \alpha \mathcal{E}_{img}(\phi) + \beta \mathcal{E}_{mask}(\phi) \tag{7}$$

where $\mathcal{E}_{\mathrm{img}}$ is an optional image-level similarity term and $\mathcal{E}_{\mathrm{mask}}$ measures the consistency between the warped source probability map and the target probability map. In this work, $\mathcal{E}_{\text{feat}}$ is the primary multimodal matching signal, while image- and mask-level terms are used as auxiliary constraints.

## 3.3 Geometric regularization term

The geometric regularization term $\mathcal{R}_{\text{geo}}$ constrains the local behavior of the estimated deformation field. Let $\Omega$ denote the computational registration domain, and let the source-to-target deformation be represented as

$$\phi(x) = x + u(x), x \in \Omega, \tag{8}$$

Where $\mathrm{u}$ is the dense displacement field. To suppress anatomically implausible deformation, we regularize $\mathrm{u}$ using first-order smoothness, Jacobian-based folding control, and second-order bending constraints:

$$\mathcal{R}_{geo}(\phi) = \frac{1}{|\Omega|} \sum_{x \in \Omega} \eta(\mathrm{x}) [\lambda_{\mathrm{s}} \| \nabla u(x) \|_{\mathrm{F}}^{2} + \lambda_{\mathrm{j}} \mathrm{P}_{\mathrm{jac}}(\mathrm{J}_{\emptyset}(\mathrm{x})) + \lambda_{\mathrm{b}} \| \nabla^{2} u(x) \|_{\mathrm{F}}^{2} ] \tag{9}$$

where $\mathrm{J}_{\phi}(\mathrm{x}) = \mathrm{I} + \nabla \mathrm{u}(\mathrm{x})$ is the spatial Jacobian of $\phi$, $\eta(\mathrm{x})$ is a region-aware weighting map, and $\lambda_{\mathrm{s}}$, $\lambda_{\mathrm{j}}$ and $\lambda_{\mathrm{b}}$ are balancing coefficients. Here, $\| \nabla u(x) \|_{\mathrm{F}}^{2}$ denotes the squared Frobenius norm of the displacement gradient, measuring first-order spatial variation of the vector field. The term $\| \nabla^{2} u(x) \|_{\mathrm{F}}^{2}$ denotes the squared norm of the component-wise second-order spatial derivatives, corresponding to a bending-energy penalty. The Jacobian penalty is used to discourage folding and severe local collapse, for example by penalizing non-positive or near-zero Jacobian determinants:

$$\mathrm{P}_{\mathrm{jac}}(\mathrm{J}_{\emptyset}(\mathrm{x})) = \left[ max \left( 0, \epsilon - \{ \det J_{\phi}(x) \right) \right]^{2} \tag{10}$$

Here, the smoothness term encourages neighboring voxels to move coherently, the Jacobian term controls local folding and extreme volume distortion, and the bending term penalizes high-frequency oscillation of the displacement field. In organ-centered registration, $\eta(\mathrm{x})$ is derived from the organ probability map or distance transform, assigning higher weights to the organ region and its boundary transition band while reducing the influence of irrelevant background tissues.

Thus, $\mathcal{R}_{geo}$ does not define anatomical correspondence by itself. Instead, it restricts the feasible deformation space in Eq. (1), ensuring that the deformation selected by the observation and prior terms remains smooth, locally plausible, and suitable for downstream image fusion.

## 3.4 Structure prior and weak correspondence term

The structure-prior term $\mathcal{C}_{\mathrm{prior}}$ introduces anatomical information that is not fully captured by feature similarity or deformation regularization. In this work, the prior is derived from organ probability maps and weak distributional correspondences, and is mainly used for spatial weighting and rigid prealignment.

Let $P_s$ and $P_{\mathrm{t}}$ denote the source and target organ probability maps. They are normalized into anatomical distributions

$$\mu_s(y)=\frac{P_s(y)}{\int_{\Omega_s} P_s(y)dy}, \qquad \mu_t(x)=\frac{P_t(x)}{\int_{\Omega_t} P_t(x)dx} \tag{11}$$

These distributions describe the spatial support of the target anatomy but do not define voxel-wise correspondence. We therefore estimate weak structural correspondence at the distribution level. Specifically, robust optimal-transport-based weighting and Wasserstein barycenter mapping are used to obtain a sparse set of representative correspondences ,

$$\mathrm{M}=\{(\mathfrak{p}_k, \mathfrak{q}_k, \omega_k\}_{k=1}^{\mathrm{K}}$$

where $\mathrm{p_k}\in\Omega_{\mathrm{s}}$, $\mathrm{q_k}\in\Omega_{\mathrm{t}}$, and $\omega_k$ denotes the correspondence confidence.

The correspondence set is used to estimate a structure-prior-guided rigid initialization,

$$(R^*, t^*)=\arg\min_{R,t}\sum_{k=1}^{\mathrm{K}} \omega_k \|R\mathfrak{p}_k + t - \mathfrak{q}_k\|_2^2 \tag{12}$$

where R is constrained to be a rotation matrix. This initialization defines the coarse source-to-target mapping

$$\phi_0(y) = R^* y + t^* \tag{13}$$

The prior term can also be expressed as a sparse correspondence constraint,

$$\mathcal{C}_{prior}(\phi) = \frac{1}{\mathrm{K}}\sum_{k=1}^{\mathrm{K}} \omega_k \|\phi(\mathfrak{p}_k) - \mathfrak{q}_k\|_2^2 \tag{14}$$

when explicit weak correspondence supervision is used. In our framework,

however, $\mathcal{C}_{\mathrm{prior}}$ is primarily implemented through rigid prealignment, ROI construction, and probability-map-derived spatial weighting rather than as a dense correspondence label. This avoids over-constraining the deformable field with imperfect masks while still reducing the search space before local refinement.

## 3.5 Network-based solver

As illustrated in Fig. 1, the proposed network-based solver implements Eq. (1) through three coupled components: a segmentation feature extractor, a geometry feature network, and a deformable registration network. The segmentation network provides organ probability maps and intermediate structural features; the geometry feature network projects these features into a spatially traceable representation space; and the deformable registration network estimates the final source-to-target deformation under structural priors and geometric regularization.

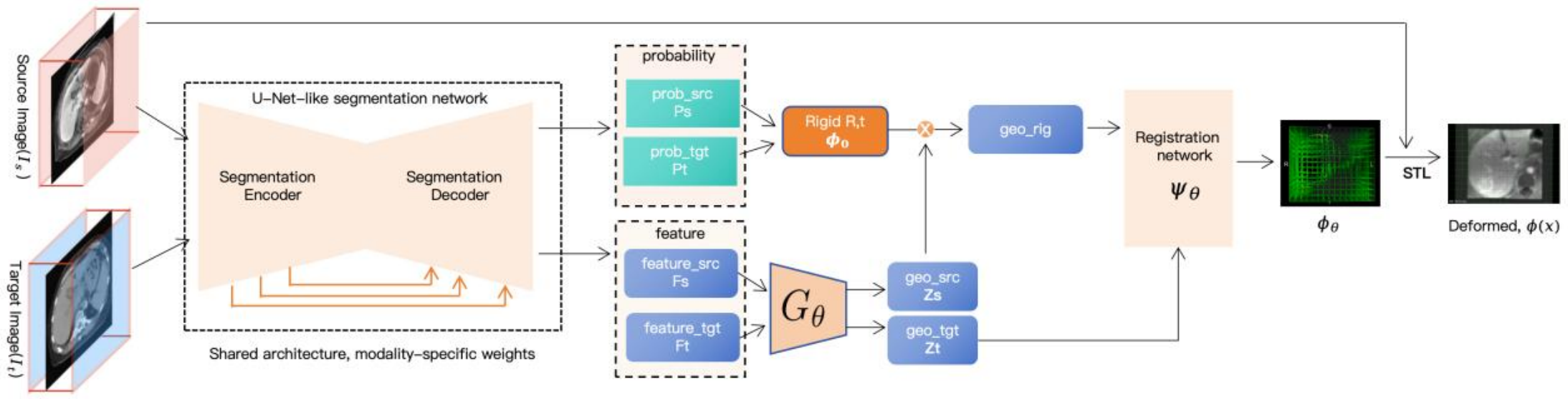

Fig. 1 Overview of the proposed GeometryMorph framework for multi-modal medical image registration. Given a source volume ($\mathrm{I_s}$) and a target volume ($\mathrm{I_t}$), modality-specific segmentation networks extract anatomical probability maps and feature representations. A shared geometry feature network ($G_\theta$) maps both source and target features into a geometry-consistent feature space. A robust optimal transport module is then used to establish weak anatomical correspondences and estimate a coarse rigid transformation for global pre-alignment. The pre-aligned source geometry features and target geometry features, together with OT-derived correspondence weights, are fused by a deformable registration network to predict the dense deformation field ($\phi$). The final registered source volume ($\mathrm{I_s^{warp}} = \mathrm{W}(\mathrm{I_s}; \phi)$) is obtained by resampling the source volume onto the target grid using backward sampling in a spatial transformer network (STN).

The segmentation feature extractor can be instantiated by a standard U-Net-like architecture. In this work, we use the last decoder feature before the segmentation prediction head as the structural feature representation. Compared with early-layer features, this feature contains stronger organ-level semantic and boundary information and is less dominated by modality-specific local texture. It also avoids introducing excessive multi-scale feature fusion into the registration solver. Given the source and target images, the segmentation networks produce probability maps $P_s$, $P_{\mathrm{t}}$ and final-layer segmentation features $F_s$, $F_{\mathrm{t}}$.

Before deformable registration training, we first pretrain a shared geometry feature network (G), which is then used as a weight-shared feature extractor for both the source and target inputs. As defined in Eq. (3), they project the final-layer segmentation features into geometry-consistent representations. Their training follows the equivariance constraint in Eq. (4), with the corresponding geometry feature loss defined in Eq. (5). After this stage, the trained geometry feature networks are used to generate $Z_s$ and $Z_{\mathrm{t}}$ for registration.

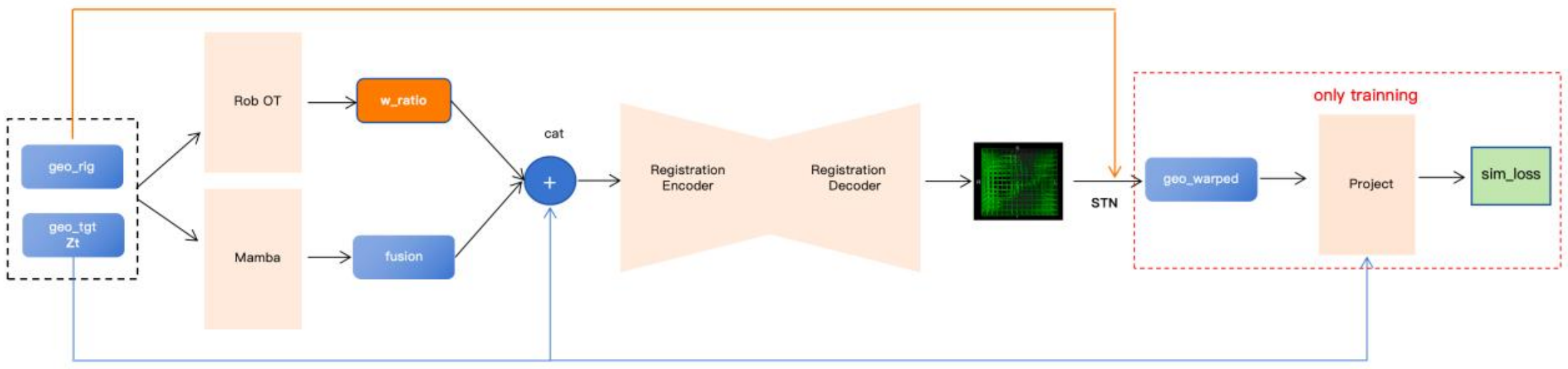

Fig. 2. Overview of the proposed deformable registration network.Given the prealigned source geometric feature ( geo_rig) and the target geometric feature (geo_tgt ), the network first performs Robust Optimal Transport (RobOT) to compute correspondence-aware weights (w_ratio). These weights are used to guide Mamba-based feature fusion, after which a U-Net-like deformation estimator predicts the dense residual elastic deformation field. During training, a projection head is introduced to map the warped source feature and the target feature into a shared space for similarity-based geometry-consistency supervision. The projection head is discarded at inference, and only the deformation estimation pathway is retained.

As illustrated in Fig.2, the deformable registration network estimates a residual dense deformation after structure-prior-guided rigid prealignment. The initial rigid transformation $\phi_0$ is obtained from organ probability maps and weak correspondences derived by robust OT weighting and Wasserstein barycenter mapping. After applying $\phi_0$, the registration network takes the prealigned source representation, the target representation, and probability-map-derived spatial priors as input, and predicts a residual displacement field $u_\theta$ . The residual deformation is written as

$$\psi_\theta = x + u_\theta(x) \tag{15}$$

and the final source-to-target deformation is obtained by composition,

$$\phi_\theta = \psi_\theta \circ \phi_0 \tag{16}$$

Here, $\phi_0$ accounts for global pose discrepancy, while $\psi_\theta$ models local non-rigid anatomical variation.In implementation, image warping is performed using a spatial transformer network (STN) with backward sampling: each location on the target grid is mapped to the corresponding source-image coordinate for interpolation.

During training, a similarity computation module evaluates the feature-level consistency between the warped source geometry representation and the target geometry representation. This module provides the main multimodal matching signal for optimizing the deformable registration network, together with the geometric regularization in Section 3.3 and the structure-prior constraints in Section 3.4. The OT-derived weights and sparse correspondences are used as auxiliary guidance for initialization, spatial weighting, or sparse correspondence supervision, rather than as dense deformation labels.

With the segmentation feature extractor and geometry feature networks fixed, the deformable registration network is trained by minimizing

$$\mathcal{L}_{reg} = \mathcal{E}_{\text{obs}} + \lambda \mathcal{R}_{geo}(\phi) + \gamma \mathcal{C}_{prior}(\phi) \tag{17}$$

At inference time, neither the geometry-feature training loss nor the similarity computation module used for optimization is required. The trained segmentation network, geometry feature network, rigid prealignment module, and deformable registration network are used sequentially to generate the final deformation field.

## 3.6 Training strategy

The training procedure focuses on two main stages: geometry feature learning and deformable registration training. Organ probability maps and final-layer structural features are obtained from a separately trained segmentation model and are used as structural priors for the proposed registration solver. The segmentation model is not the focus of this work and is not optimized jointly with the geometry feature network or the deformable registration network. Data preprocessing, including resampling, ROI extraction, and intensity normalization, is described in the experimental setup. The overall training procedure is summarized in Algorithm 1.

**1. Geometry feature learning**

The geometry feature networks are trained before the deformable registration network. Given segmentation features $F_m$ extracted from different modalities $m \in (\text{CT, MR})$, training samples are constructed by applying random spatial transformations to the feature maps. In particular, rotations are sampled from SO(3) to encourage the learned representation to preserve three-dimensional spatial transformation behavior.

For a sampled transformation T, the geometry feature network is optimized using the equivariance constraint in Eq. (4), with the corresponding geometry feature loss defined in Eq. (5). Features from multiple modalities are used jointly during this stage, so that the geometry feature networks learn to suppress modality-dependent appearance variations while preserving common anatomical structure. After this stage, the geometry feature networks are fixed and used to generate geometry-consistent representations for registration.

## 2. Deformable registration training

The deformable registration network is trained after structure-prior-guided rigid prealignment. For each image pair, the source probability map and source geometry feature are first transformed by the rigid initialization. The network therefore receives coarsely aligned source features and target features, rather than the original unaligned pair.

Before feature fusion, robust optimal transport is applied to the prealigned source and target anatomical distributions to estimate auxiliary weighting information, denoted by $w$ and $v$. These weights encode the reliability of weak structural correspondence and are concatenated with the geometry features as additional guidance. The Mamba-based fusion network then uses the weighted geometry features and OT-derived guidance to predict the residual displacement field. The residual deformation, final deformation composition, and registration loss follow Eq. (15), Eq. (16), and Eq. (17), respectively.

During training, a similarity computation module evaluates the feature-level consistency between the warped source geometry representation and the target geometry representation. This module provides the main optimization signal for the deformable registration network. Without this feature-level similarity module, the network receives only weak structural guidance and deformation regularization, which is insufficient for stable convergence in multimodal deformable registration.

With the geometry feature networks fixed, the deformable registration network is optimized using the registration objective in Eq. (17). Here, $\mathcal{E}_{\mathrm{obs}}$ is mainly computed in the geometry feature space, $\mathcal{R}_{\mathrm{geo}}$ regularizes the predicted deformation field, and $\mathcal{C}_{\mathrm{prior}}$ incorporates structure-prior and OT-guided weak correspondence constraints.

At inference time, the similarity computation module is not required. The trained segmentation network, geometry feature network, structure-prior rigid prealignment module, and deformable registration network are applied sequentially to produce the final deformation field.

**Algorithm 1** Training of the Proposed Geometry-Consistent Registration Framework

**Require:** Multimodal training images $\{I_m\}_{m \in \mathcal{M}}$, paired registration data $\{(I_s, I_t)\}$, segmentation networks $E_m$, geometry feature networks $G_m$, and deformable registration network $H_\theta$

**Ensure:** Trained geometry feature networks $G_m$ and deformable registration network $H_\theta$

Train or adapt the segmentation networks $E_m$ to obtain organ probability maps $P_m$ and final-layer structural features $F_m = E_m(I_m)$.

**Stage 1: Geometry feature learning**

**for** each training iteration **do**

  Sample a modality $m \in \mathcal{M}$ and an image $I_m$.

  Extract the final-layer segmentation feature $F_m = E_m(I_m)$.

  Sample a rigid transformation $T = (R, \mathbf{t}) \in SE(3)$, where $R \in SO(3)$ and $\mathbf{t} \in R^3$.

  Compute the geometry feature loss $\mathcal{L}_{geo\text{-}feat}$ according to Eq. (5).

  Update the geometry feature network $G_m$.

**end for**

Fix the trained geometry feature networks $G_m$.

**Stage 2: Deformable registration training**

**for** each training iteration **do**

  Sample a source-target image pair $(I_s, I_t)$.

  Extract organ probability maps $P_s, P_t$ and final-layer structural features $F_s, F_t$.

  Generate geometry-consistent representations $Z_s, Z_t$ using Eq. (3).

  Estimate the rigid initialization $\phi_0$ from $P_s, P_t$ using robust OT weighting, WBM correspondence, and weighted rigid fitting.

  Warp the source image, probability map, and geometry feature representation by $\phi_0$.

  Compute RobOT-derived guidance weights $w, v$ from the prealigned anatomical distributions.

  Feed the prealigned source representation, target representation, and OT-derived guidance $(w, v)$ into $H_\theta$.

  Predict the residual deformation and compose the final deformation according to Eq. (15) and Eq. (16).

  Compute the feature-level similarity using the training-time similarity module.

  Compute the registration loss according to Eq. (17).

  Update the deformable registration network $H_\theta$.

**end for**

**return** Trained $G_m$ and $H_\theta$.

# 4. Experiments

To evaluate the effectiveness and cross-domain robustness of the proposed multimodal registration framework, we conducted experiments on an in-house CT– MR dataset and the public Learn2Reg (L2R) dataset.

# 4.1 Datasets and Preprocessing

1. In-house CT – MR dataset: The in-house dataset was collected from the Department of Radiology at Shanghai East Hospital, Tongji University, and contains 440 paired abdominal CT and T1-weighted MR scans. Lesion annotations and subsequent reviews were performed by radiologists holding the professional title of Associate Chief Physician. For each case, the CT and T1-weighted MR volumes were acquired from the same patient but were not necessarily obtained in the same imaging session. The scans were collected between December 2021 and April 2025, covering a clinical period of approximately 3.3 years. The absolute acquisition interval between paired CT and T1-weighted MR scans ranged from 0 to 211 days, with a mean interval of 9.4 days and a median interval of 2 days. Approximately 90% of the paired studies had an acquisition interval between 1 and 17 days, indicating that most CT and MR scans were acquired within the same clinical episode. The patient ages ranged from 17 to 91 years. The dataset was divided into training, validation, and testing sets comprising 358, 45, and 37 paired studies, respectively.

In this study, T1-weighted MR images and CT images were used for multimodal registration validation. The T1-weighted MR volume was treated as the source image and the CT volume as the target image. The raw CT volumes had a fixed in-plane size of $512 \times 512$ voxels, with the number of slices ranging from 101 to 940. The in-plane spacing ranged from 0.5566 mm to 0.9355 mm, and the slice thickness ranged from 0.625 mm to 2.0 mm, with a median value of 1.25 mm. The raw T1-weighted MR volumes showed larger variations in image size and spatial resolution. Their in-plane size ranged from $192 \times 192$ to $512 \times 512$ voxels, with the number of slices ranging from 20 to 120. The in-plane spacing ranged from 0.4102 mm to 1.3889 mm, and the slice thickness ranged from 2.0 mm to 10.0 mm.

Since the paired CT and T1-weighted MR scans were acquired under different imaging protocols and spatial configurations, direct voxel-wise correspondence could not be assumed. Therefore, all cases were preprocessed before registration. Both CT and T1-weighted MR volumes were resampled to a common voxel spacing of $1.0 \times 1.0 \times 1.5$ mm. CT intensities were clipped to the Hounsfield unit range of [-1000, 1000] and then normalized to [0, 1] using min-max normalization, while T1-weighted MR images were normalized using z-score normalization. The segmentation network was trained using a patch-based strategy. For the registration network, images were cropped around the liver region and then padded to ensure that each spatial dimension was a multiple of 16.

These preprocessing steps were used to construct comparable input volumes for the registration framework, while preserving the inherent cross-modality and cross-time anatomical discrepancies between CT and T1-weighted MR scans.

2. Learn2Reg dataset: The public Learn2Reg (L2R) abdominal CT– MR dataset was used as an external benchmark to evaluate the cross-domain robustness of the proposed registration solver. Unlike the in-house dataset used for model development, L2R provides abdominal CT and MR scans from a different data source with different imaging protocols and spatial characteristics. In our experiments, the geometry representation network and deformable registration network trained on the in-house CT– MR dataset were directly transferred to L2R without retraining, while only the segmentation model was adapted to generate organ probability maps for the L2R scans. The paired L2R cases with available anatomical labels were used for quantitative evaluation.

## 4.2 Evaluation Metrics

Since ground-truth deformation fields are generally unavailable for clinical CT-to-MR registration, we evaluated the registration performance from three complementary perspectives: anatomical overlap, deformation regularity, and target registration error.

First, anatomical alignment was evaluated using the Dice similarity coefficient (DSC) between the warped moving label and the fixed label. In our experiments, the T1-weighted MR image was treated as the moving image and the CT image as the fixed image. After registration, the anatomical labels of the moving image were warped into the CT space using the predicted transformation. For an anatomical structure (S), DSC is defined as

$$\text{DSC}(S_m \circ \phi, S_f) = \frac{2|W(S_m \circ \phi) \cap S_f|}{|W(S_m \circ \phi)| + |S_f|}$$

where $S_m$ and $S_f$ denote the moving and fixed anatomical labels, respectively, and $\phi$ is the estimated spatial transformation, and $W(S_m; \phi)$ denotes the moving label map resampled onto the fixed-image grid through backward sampling. A higher DSC indicates better organ-level anatomical alignment.

Second, the regularity of the predicted deformation field was evaluated using the Jacobian determinant. The Jacobian determinant reflects the local volume change induced by the transformation. We reported the percentage of voxels with non-positive Jacobian determinants, denoted as $|J_\phi| \leq 0$, to quantify folding regions in the deformation field. A lower folding ratio indicates better deformation regularity and topology preservation.

Third, we computed the target registration error (TRE) to evaluate the spatial alignment accuracy of corresponding lesion landmarks. Specifically, corresponding lesion centers were identified in paired CT and T1-weighted MR scans, and the Euclidean distance between the warped moving lesion center and the fixed lesion center was measured in physical space. TRE is defined as

$$\text{TRE} = |\phi(\mathbf{p}_m) - \mathbf{p}_f|_2$$

where $\mathbf{p}_m$ and $\mathbf{p}_f$ denote the corresponding lesion center coordinates in the moving and fixed images, respectively. TRE was computed in millimeters after image resampling and registration.

It should be emphasized that the lesion landmarks used for TRE evaluation were not involved in the training process. They were used only for independent evaluation of registration accuracy. Therefore, TRE provides a complementary assessment beyond organ-level Dice overlap and better reflects the local spatial alignment of internal anatomical or pathological structures.

## 4.3 Implementation Details

Our proposed method was implemented in Python using the PyTorch library. All medical images were resampled and preprocessed as described in Section 4.1 before being fed into the networks. The T1-weighted MR volume was used as the moving image, and the CT volume was used as the fixed image. For the registration network, the input volumes were cropped around the liver region and padded so that each spatial dimension was divisible by 16.

For the RobOT-based geometric matching module, the weight map (w) was estimated on downsampled input volumes to reduce computational cost and memory consumption. The resulting weight map was then interpolated back to the original input resolution and used in the subsequent registration process. For the Mamba-based feature fusion module, we adopted a chunk-based processing strategy to handle 3D volumetric features efficiently and avoid excessive memory usage when processing long spatial sequences.

The registration network was optimized using the objective function described in Section 3. During training, the moving T1-weighted MR image was warped toward the fixed CT image using the predicted transformation. Image intensities were warped using trilinear interpolation, while anatomical labels were warped using nearest-neighbor interpolation for evaluation. The deformation field was regularized to encourage smooth and plausible spatial transformations.

All models were trained on an NVIDIA H200 GPU with a batch size of 2. We used the AdamW optimizer with an initial learning rate of $1 \times 10^{-4}$. The registration network was trained for 50 epochs, and the model with the best validation performance was selected for testing.

## 4.4 Comparison Experiments

### 1. Results on the In-house Dataset

We first evaluated all methods on the in-house CT–MR test set containing 37 paired cases. The initial alignment and the rigid pre-alignment result were included as reference states. VoxelMorph and TransMorph were used as learning-based baselines. For TransMorph, three representative checkpoints were additionally evaluated to investigate the relationship between organ overlap and deformation regularity. These checkpoints are denoted as TransMorph-L, TransMorph-M, and TransMorph-H, corresponding to progressively higher liver Dice on the validation set. They should therefore be interpreted as low-, medium-, and high-overlap operating points of the same registration architecture rather than as three independent methods. All quantitative values reported in Table 2 were independently calculated on the held-out test set.

Importantly, no lesion-related information was used during model training. Lesion masks, lesion locations, lesion centroids, cross-modal lesion correspondences, and all lesion-derived evaluation measures were excluded from the training objectives, input features, geometric constraints, hyperparameter selection, and checkpoint selection. They were introduced only after registration to provide an independent evaluation of intrahepatic correspondence. Therefore, the lesion-level results reflect the ability of each method to preserve internal anatomical structures without explicit lesion supervision.

Registration performance was evaluated at three complementary levels. Liver Dice and liver HD95 were used to measure global organ overlap and boundary alignment. Lesion Dice and the mean distance between matched lesion centroids were used to evaluate intrahepatic correspondence independently of the liver boundary. Finally, the proportion of non-positive Jacobian determinants within the liver region was used to quantify local folding and deformation irregularity.

Table 2. Quantitative registration results on the in-house CT–MR dataset. Liver metrics evaluate global organ alignment, whereas lesion Dice and centroid distance evaluate intrahepatic correspondence. Values are reported as mean ± standard deviation over 37 test cases. TransMorph-L, TransMorph-M, and TransMorph-H denote checkpoints with progressively higher validation-set liver overlap.

| Method | Liver Dice ↑ | Liver HD95 (mm) ↓ | Lesion Dice ↑ | Lesion centroid distance (mm) ↓ | Non-positive JacDet (%) ↓ |
| --- | --- | --- | --- | --- | --- |
| Initial | 0.8651 ± 0.0615 | 5.799 ± 2.140 | 0.7602 ± 0.1305 | 5.682 ± 3.270 | – |
| Pre-alignment | 0.9023 ± 0.0274 | 4.294 ± 1.256 | 0.8062 ± 0.0708 | 4.490 ± 2.948 | – |
| VoxelMorph | 0.9189 ± 0.0293 | 7.661 ± 2.238 | 0.7969 ± 0.0779 | 9.403 ± 10.275 | 6.6630 ± 2.2423 |
| TransMorph-L | 0.8914 ± 0.0369 | 7.904 ± 2.436 | 0.7839 ± 0.0915 | 8.655 ± 4.035 | 0.1060 ± 0.1642 |
| TransMorph-M | 0.9077 ± 0.0329 | 7.305 ± 2.481 | 0.7873 ± 0.0887 | 8.539 ± 3.977 | 0.8732 ± 0.6001 |
| TransMorph-H | 0.9416 ± 0.0228 | 6.338 ± 2.435 | 0.7319 ± 0.1377 | 10.074 ± 8.468 | 17.5804 ± 4.7320 |
| Proposed | **0.9662 ± 0.0077** | **1.414 ± 0.408** | **0.8391 ± 0.0574** | **3.215 ± 2.252** | **0.0038 ± 0.0056** |

At the organ level, the proposed method achieved the highest liver Dice of 0.9662 and the lowest liver HD95 of 1.414 mm. Compared with the pre-aligned state, the proposed method increased liver Dice from 0.9023 to 0.9662 and reduced HD95 from 4.294 mm to 1.414 mm. VoxelMorph and TransMorph-H also improved liver Dice to 0.9189 and 0.9416, respectively. However, their HD95 values increased to 7.661 mm and 6.338 mm, both exceeding the pre-alignment error. Similar behavior was observed for TransMorph-L and TransMorph-M. These results indicate that an increase in volumetric overlap does not necessarily correspond to improved local boundary alignment.

The case-wise distributions shown in Fig. 3(a) further demonstrate that the proposed method consistently achieved high liver overlap across the test set, with a narrower interquartile range and fewer low-performing cases than the baseline methods. In contrast, the liver Dice distributions of VoxelMorph and TransMorph were more dispersed, indicating greater sensitivity to individual anatomical and cross-modal variations.

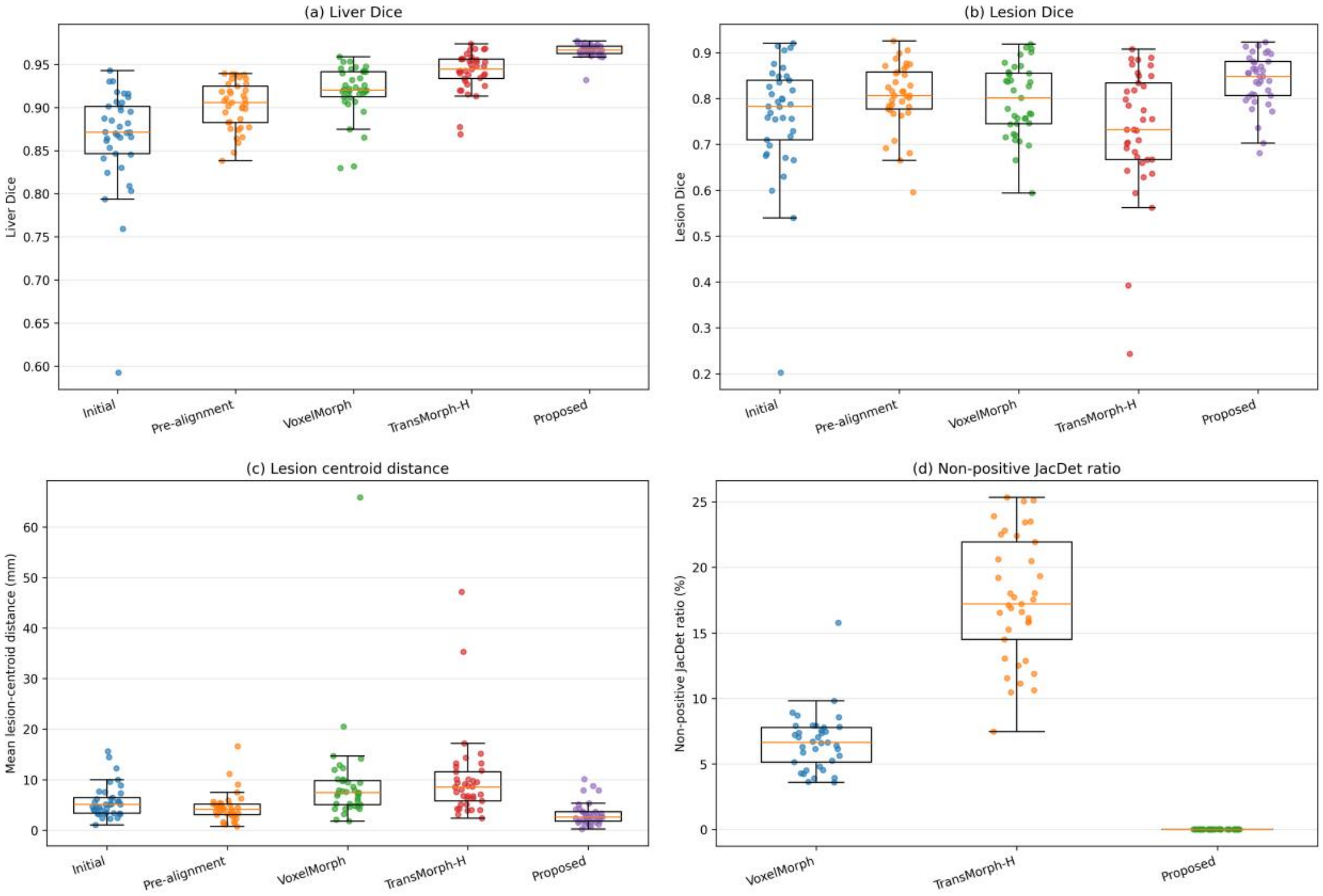

Fig 3. Case-wise distributions of registration performance on the in-house dataset.
(a) Liver Dice.
(b) Lesion Dice.
(c) Mean distance between matched lesion centroids.
(d) Proportion of non-positive Jacobian determinants within the liver region.

Each box represents the interquartile range, the horizontal line indicates the median, and the overlaid points represent individual test cases. For visual clarity, TransMorph-H is shown as the representative TransMorph configuration in the four-panel distribution figure; the complete comparison among TransMorph-L, TransMorph-M, and TransMorph-H is reported in Table 2.

The lesion-level results revealed a more substantial difference between the methods. The proposed method improved lesion Dice from 0.8062 after pre-alignment to 0.8391 and reduced the mean lesion-centroid distance from 4.490 mm to 3.215 mm. By contrast, none of the baseline configurations improved intrahepatic correspondence relative to the pre-aligned state. VoxelMorph reduced lesion Dice to 0.7969 and increased the centroid distance to 9.403 mm. The corresponding lesion Dice values for TransMorph-L, TransMorph-M, and TransMorph-H were 0.7839, 0.7873, and 0.7319, while their centroid distances were 8.655 mm, 8.539 mm, and 10.074 mm, respectively.

These observations demonstrate that liver-level overlap alone is insufficient to evaluate deformable registration. In particular, TransMorph-H achieved the highest liver Dice among the baseline configurations, but simultaneously produced the lowest lesion Dice and the largest lesion-centroid error. Therefore, the improved external liver overlap was not accompanied by more accurate intrahepatic correspondence. Instead, the deformation introduced additional displacement and distortion of internal lesions.

This difference is also evident in the case-wise distributions shown in Fig. 3(b) and Fig. 3(c). The proposed method produced a higher and more concentrated lesion Dice distribution, whereas TransMorph-H exhibited several pronounced low-Dice cases. Similarly, the lesion-centroid distances of VoxelMorph and TransMorph-H showed substantially longer upper tails, indicating severe internal misalignment in a subset of cases. The proposed method reduced both the central tendency and the dispersion of the lesion-centroid error.

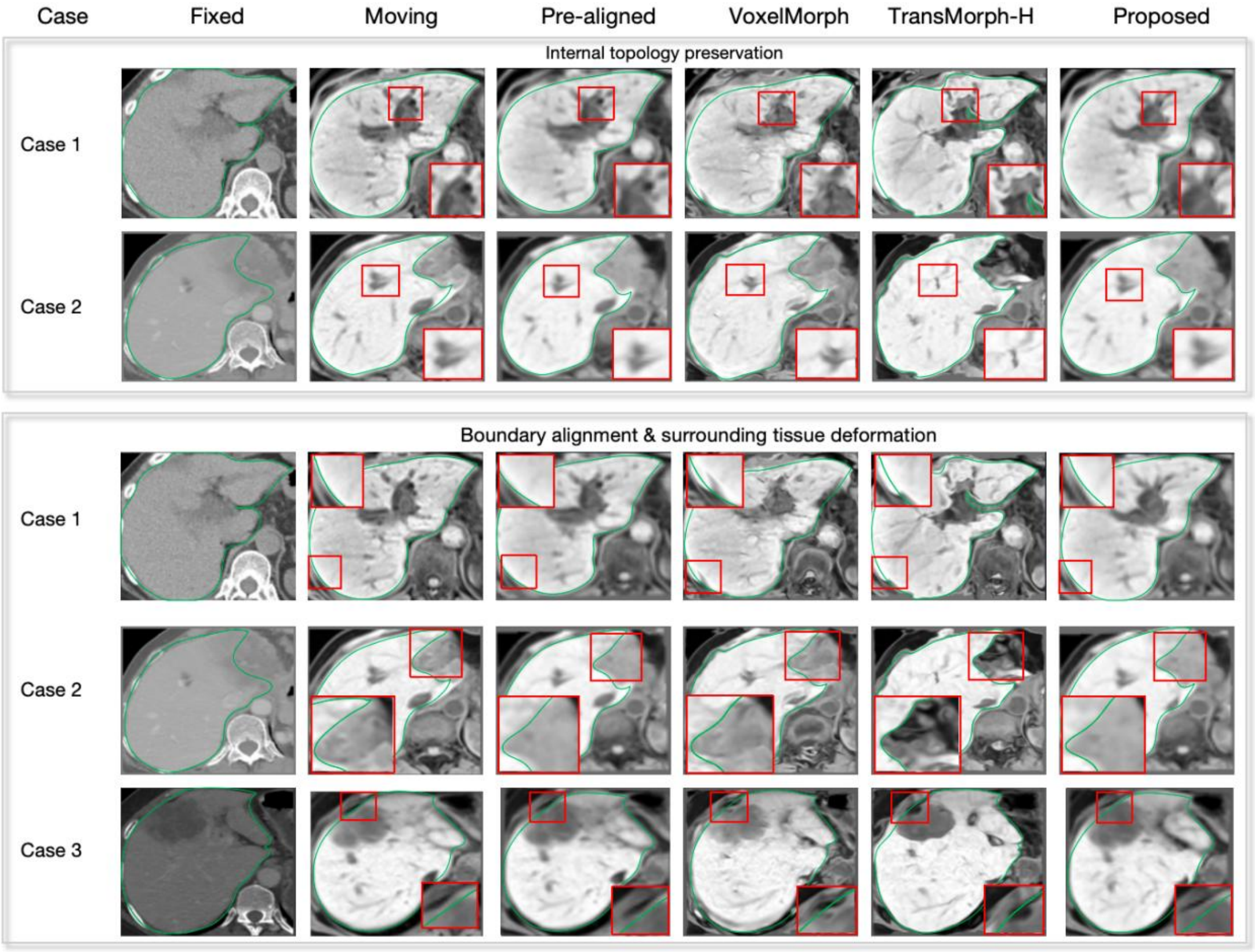

Fig. 4. Qualitative comparison of 2D liver registration results. The columns show the fixed image, moving image, pre-aligned image, and registration results produced by VoxelMorph, TransMorph-H, and the proposed method. Liver boundaries are delineated in green. The red boxes mark selected regions, and the larger red-bordered insets provide magnified views of the corresponding local details. The enlarged views illustrate differences in the preservation of intrahepatic structures and the deformation of tissues near the liver boundary. The proposed method aligns the liver contour with the fixed image while preserving the topology of the original internal structures and avoiding visually apparent, unrealistic deformation in the surrounding regions.

The Jacobian-based results provide further evidence of an overlap–regularity trade-off in TransMorph. As the liver Dice increased from TransMorph-L to TransMorph-M and TransMorph-H, 0.8914 → 0.9077 → 0.9416, the proportion of non-positive Jacobian determinants increased monotonically from 0.1060% → 0.8732% → 17.5804%.

Thus, the improvement in liver overlap was accompanied by a substantial deterioration in deformation regularity. The increase from TransMorph-M to TransMorph-H was particularly pronounced: liver Dice improved by approximately 3.4 percentage points, whereas the folding ratio increased from less than 1% to more than 17%.

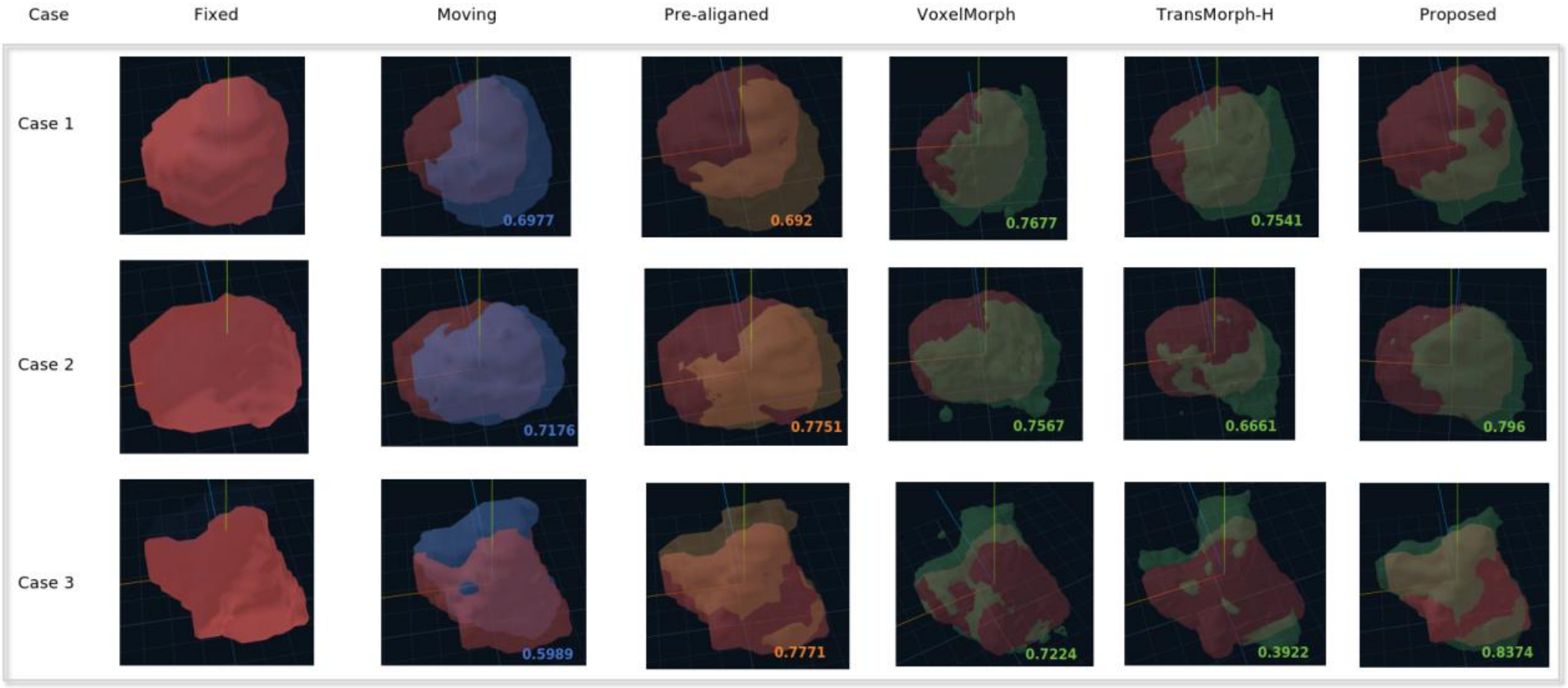

Fig. 5 Three-dimensional lesion registration results corresponding to the three cases shown in Figure 4. The value displayed in each panel denotes the Dice coefficient between the warped lesion and the target lesion in the fixed image. Compared with the pre-aligned results and the baseline registration methods, the proposed method achieves more accurate lesion overlap while better preserving the original lesion topology, demonstrating improvements in both topological consistency and Dice coefficient.

The lesion-level results suggest that this trade-off is nonlinear. Lesion Dice and centroid distance remained similar between TransMorph-L and TransMorph-M, indicating that the moderate increase in liver Dice did not translate into improved intrahepatic alignment. At the high-overlap operating point, however, the marked increase in deformation folding was accompanied by a clear deterioration in lesion Dice, lesion HD95, and centroid correspondence. Therefore, the data do not suggest that lesion error increases monotonically at every stage of overlap optimization, but they do show that aggressive optimization toward higher liver Dice can eventually compromise both deformation regularity and internal anatomical consistency. Importantly, because lesion annotations and lesion-derived correspondences were never used during training, hyperparameter tuning, or checkpoint selection, these lesion-level results provide an independent evaluation of intrahepatic structure preservation rather than a direct consequence of lesion supervision.

VoxelMorph exhibited a similar discrepancy between organ overlap and deformation quality. Although its liver Dice was higher than that of the pre-aligned state, its non-positive Jacobian ratio reached 6.6630%, and its lesion-centroid distance more than doubled relative to pre-alignment. This indicates that the problem is not restricted to the Transformer architecture, but may arise more generally when overlap-driven registration is performed without sufficiently strong anatomical and geometric constraints.

In contrast, the proposed method achieved a non-positive Jacobian ratio of only 0.0038%, while simultaneously obtaining the highest liver Dice, the lowest liver HD95, the highest lesion Dice, and the smallest lesion-centroid distance. As illustrated in Fig. 3(d), the folding ratio of the proposed method remained close to zero across almost all test cases, whereas VoxelMorph and TransMorph-H exhibited systematically elevated values.

Table 3. Statistical comparison between the proposed method and the baseline methods on the in-house dataset. Paired Wilcoxon signed-rank tests were performed over 37 test cases. The reported p-values were adjusted using the Holm procedure across all ten comparisons. Rank-biserial correlation $\mathrm{r}_{\mathrm{rb}}$ is reported as the effect size, where positive values favor the proposed method.

| Metric | Proposed vs. VoxelMorph: adjusted (p) | $r_{\mathrm{rb}}$ | Proposed vs. TransMorph-H: adjusted (p) | $r_{\mathrm{rb}}$ |
| --- | --- | --- | --- | --- |
| Liver Dice | $1.46×10^{-10}$ | 1 | $2.18×10^{-9}$ | 0.977 |
| Liver HD95 | $4.54×10^{-7}$ | 1 | $4.54×10^{-7}$ | 1 |
| Lesion Dice | $8.27×10^{-4}$ | 0.61 | $4.54×10^{-7}$ | 0.875 |
| Lesion centroid distance | $1.46×10^{-10}$ | 1 | $3.13×10^{-9}$ | 0.972 |
| Non-positive JacDet ratio | $1.46×10^{-10}$ | 1 | $1.46×10^{-10}$ | 1 |

Paired statistical comparisons are summarized in Table 3. After Holm correction for multiple comparisons, the proposed method significantly outperformed both VoxelMorph and TransMorph-H for all five evaluation measures, with all adjusted p-values below 0.001. The effect sizes were large for all comparisons. In particular, the proposed method outperformed both baselines in all 37 test cases for liver HD95 and non-positive Jacobian ratio. The relatively smaller, although still substantial, effect size for lesion Dice against VoxelMorph reflects the greater inter-case variability of lesion appearance and correspondence.

Overall, these results demonstrate that the proposed method provides a more favorable balance among global organ alignment, intrahepatic correspondence, and deformation plausibility. This distinction is particularly important for the present dataset, where the initial and pre-aligned liver overlap was already relatively high. Under such conditions, further optimization of organ Dice alone may encourage unnecessary deformation. By incorporating explicit geometric constraints into the variational registration formulation, the proposed method improves both external liver alignment and internal lesion correspondence while maintaining an almost fold-free deformation field.

## 2. **Results on the Learn2Reg Dataset**

To further evaluate the cross-dataset generalization of the proposed framework, we conducted experiments on the public Learn2Reg abdominal CT–MR dataset. Only the organ segmentation model was retrained using the Learn2Reg data to adapt the anatomical probability maps to the target-domain image characteristics. In contrast, the geometric feature extraction module and the deformable registration network directly used the weights learned from our in-house CT–MR dataset, without retraining or fine-tuning on the Learn2Reg registration pairs. Therefore, this experiment evaluates the transferability of the learned geometric representation and deformation model across datasets and abdominal organs.

Tabel 4. Values for individual organs are reported as mean ± standard deviation. The macro average was calculated by assigning equal weight to each organ.

| Stage | Liver | Spleen | Right kidney | Left kidney | Macro average |
| --- | --- | --- | --- | --- | --- |
| Initial | 0.7375 ± 0.0833 | 0.6809 ± 0.0822 | 0.7401 ± 0.0922 | 0.7127 ± 0.1030 | 0.7178 |
| Pre-aligned | 0.7814 ± 0.0704 | 0.7658 ± 0.0778 | 0.7759 ± 0.0823 | 0.7554 ± 0.0754 | 0.7696 |
| Proposed | 0.8785 ± 0.0429 | 0.8108 ± 0.0721 | 0.8209 ± 0.0506 | 0.7893 ± 0.0391 | 0.8249 |

Table 4 reports the organ-wise registration results of the proposed method. Before registration, the mean Dice scores were $0.7375±0.0833$, $0.6809±0.0822$, $0.7401±0.0922$, and $0.7127±0.1030$ for the liver, spleen, right kidney, and left kidney, respectively. The rigid pre-alignment stage increased the corresponding Dice scores to $0.7814±0.0704$, $0.7658±0.0778$, $0.7759±0.0823$, and $0.7554±0.0754$. After deformable registration, the proposed method achieved Dice scores of $0.8785±0.0429$ for the liver, $0.8108±0.0721$ for the spleen, $0.8209±0.0506$ for the right kidney, and $0.7893±0.0391$ for the left kidney. The macro-average Dice score across the four organs increased from 0.7178 before registration to 0.7696 after rigid pre-alignment and finally to 0.8249 after deformable registration.

The improvements from the initial alignment to the final registration were 0.1410, 0.1298, 0.0808, and 0.0766 for the liver, spleen, right kidney, and left kidney, respectively. The largest improvement was observed for the liver, for which the geometric feature and registration networks had originally been trained. Nevertheless, clear improvements were also obtained for the spleen and both kidneys, although these structures were not used to train the geometric feature or registration modules. This indicates that the learned representation is not restricted to liver-specific appearance or morphology and can provide transferable structural guidance for multiple abdominal organs.

Table 5 and Fig. 6 provide a literature-based comparison with existing methods on the Learn2Reg dataset. According to the OTMorph study, VoxelMorph, VoxelMorph-diff, LapIRN, CycleMorph, and OTMorph achieved overall mean Dice scores of 0.646, 0.652, 0.557, 0.641, and 0.653, respectively, whereas the proposed method achieved an organ-wise macro-average Dice score of 0.8249. The corresponding organ-wise box plots show that the proposed method also achieved higher median Dice scores for the liver, spleen, right kidney, and left kidney, reaching 0.8685, 0.8301, 0.8309, and 0.7760, respectively. The baseline values and box plots were adopted or reconstructed from the OTMorph study, while the results of the proposed method were calculated from our case-level predictions. Therefore, these results are presented as a literature-based reference rather than a strictly controlled comparison under an identical preprocessing and evaluation protocol.

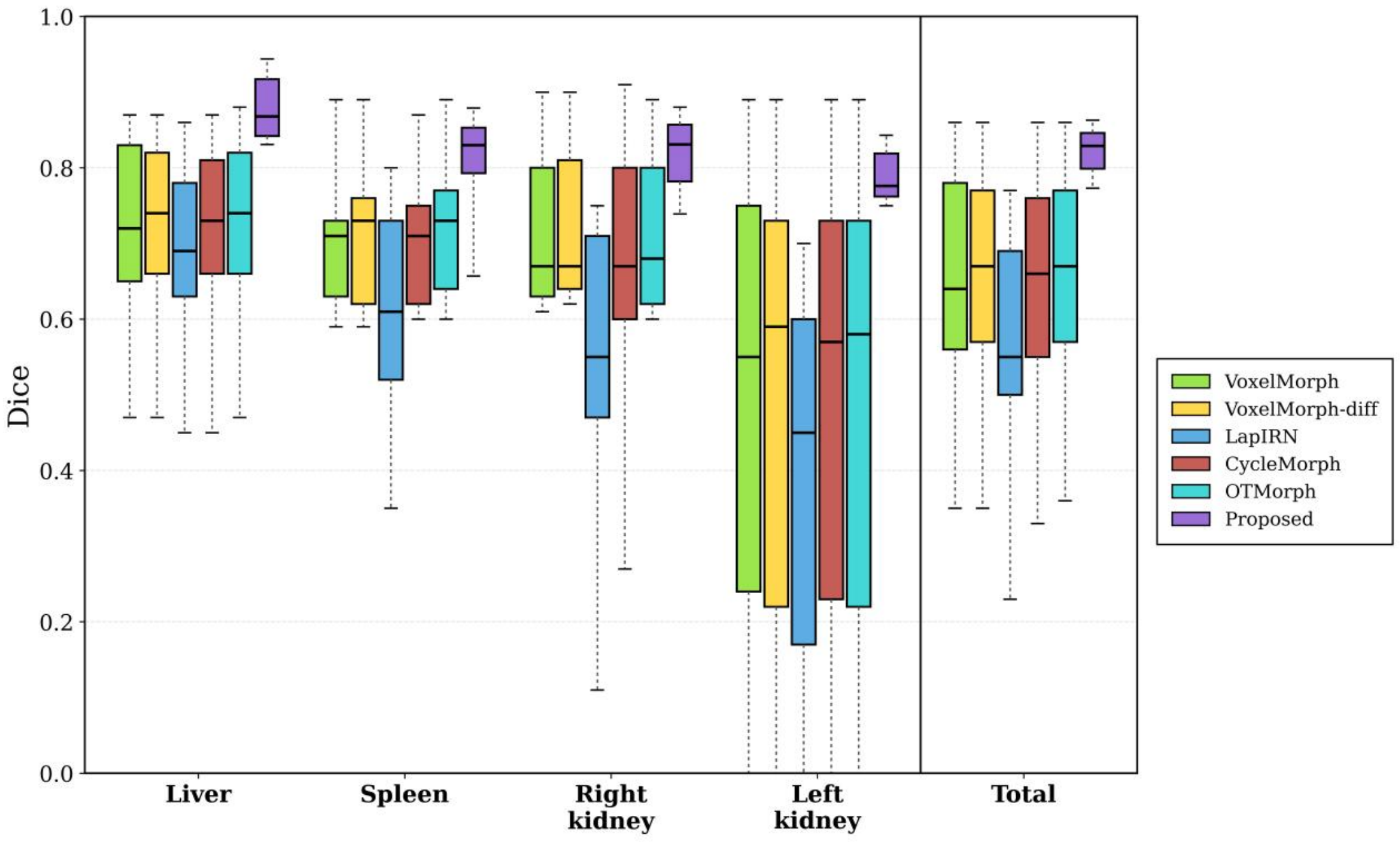

Fig. 6 further presents the organ-wise Dice distributions. The box plots of the competing methods were reconstructed according to Fig. 6 of the OTMorph study, whereas the results of the proposed method were calculated from our case-level predictions.

Specifically, the median Dice scores of the proposed method were 0.8685, 0.8301, 0.8309, and 0.7760 for the liver, spleen, right kidney, and left kidney, respectively. In comparison, the median Dice scores estimated from the box plots reported for OTMorph were approximately 0.74, 0.73, 0.68, and 0.58. The proposed method also exhibited substantially narrower Dice distributions, particularly for the liver and both kidneys, indicating improved consistency across test cases.

Table 5. The results of Initial, VoxelMorph, VoxelMorph-diff, LapIRN, CycleMorph, and OTMorph were adopted from the Learn2Reg experiment reported in the OTMorph study. The Proposed result was calculated from our predictions using the macro average of the four organ-wise Dice scores.

| Method | Overall Dice↑ |
| --- | --- |
| Initial | 0.544 |
| LapIRN | 0.557 |
| CycleMorph | 0.641 |
| VoxelMorph | 0.646 |
| VoxelMorph-diff | 0.652 |
| OTMorph | 0.653 |
| Proposed | **0.8249** |

It should be noted that the absolute initial overlap in our evaluation was higher than that reported in the OTMorph study. Consequently, the numerical comparison with the paper-reported baselines should be interpreted as a reference comparison rather than a strictly controlled head-to-head experiment. Nevertheless, the results demonstrate that, after adapting only the segmentation component, the geometric representation and registration model trained on the in-house dataset can be directly transferred to the Learn2Reg dataset and can generalize from liver registration to multiple abdominal organs.

### 3. Ablation Study of the Geometry-Consistent Representation

To investigate the contribution of the geometry-consistent representation, we compared the complete GeometryOTMorph model with an otherwise identical variant in which the geometric features were removed. All other network components, loss functions, training settings, and evaluation procedures were kept unchanged.

Table 6. Ablation study of the geometry-consistent representation on the in-house CT–MR dataset. Values are reported as mean $\pm$ standard deviation. The best result for each metric is shown in bold.

| Metric | w/o geometry representation | Proposed |
| --- | --- | --- |
| Organ Dice ↑ | 0.9606 ± 0.0103 | **0.9662 ± 0.0077** |
| Lesion Dice ↑ | 0.6893 ± 0.1314 | **0.8391 ± 0.0574** |
| Lesion centroid distance (mm) ↓ | 9.1872 ± 2.1838 | **3.215 ± 2.252** |
| Lesion volume error ↓ | 0.2901 ± 0.2195 | **0.1504 ± 0.1927** |
| Non-positive JacDet (%) ↓ | 4.2259 ± 0.9154 | **0.0038 ± 0.0056** |
| Organ volume error ↓ | **0.0393 ± 0.0293** | 0.0768 ± 0.0509 |
| Organ surface-area error ↓ | **0.0285 ± 0.0216** | 0.0648 ± 0.0336 |

Table 6 evaluates the contribution of the geometry-consistent representation by comparing proposed with an otherwise identical variant in which the geometric representation was removed. The introduction of geometric features substantially improved the registration of internal lesions. Specifically, the mean lesion Dice increased from 0.6893±0.1314 to 0.8391±0.0574, corresponding to an absolute improvement of 14.98 percentage points. Meanwhile, the standard deviation decreased markedly, indicating that the geometric representation improved not only the average accuracy but also the consistency across test cases.

A similar improvement was observed in lesion localization. The lesion centroid distance decreased from 9.1872±2.1838 mm to 3.215 ± 2.252 mm, representing an absolute reduction of 5.9722 mm, or approximately 65.0%. The relative lesion volume error was also reduced from 0.2901±0.2195 to 0.1504±0.1927. Since the lesion annotations were not used to supervise the registration network, these improvements indicate that the geometry-consistent representation provides more reliable anatomical correspondence within the liver rather than merely optimizing the external organ overlap.

The geometric representation also substantially improved deformation plausibility. Without geometric features, 4.2259%±0.9154% of the evaluated voxels had non-positive Jacobian determinants, indicating considerable local folding. GeometryOTMorph reduced this proportion to only 0.0038 ± 0.0056%, effectively eliminating most topology violations. This result suggests that the geometric representation guides the registration network toward spatially coherent correspondences and reduces the need for locally inconsistent deformation.

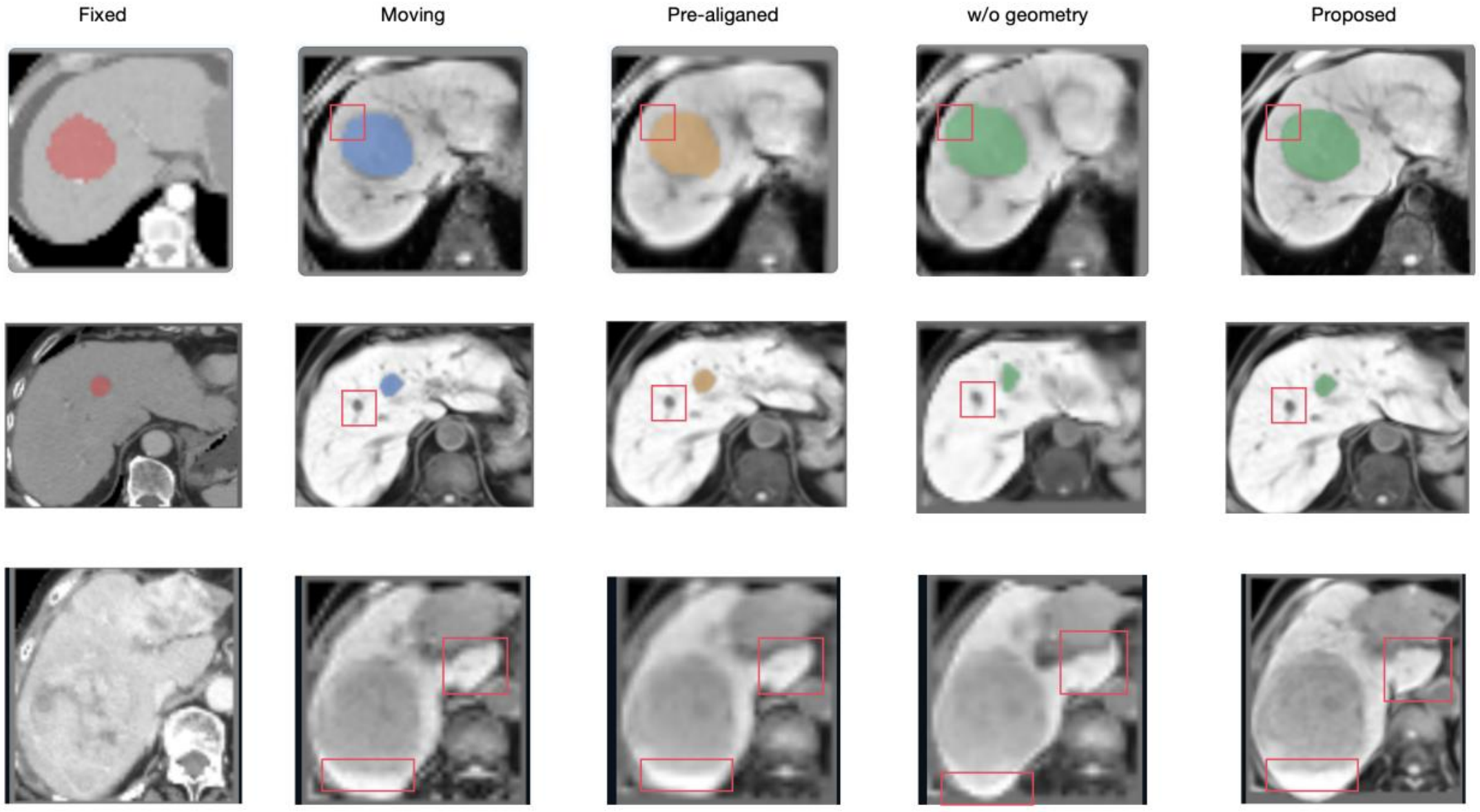

Fig. 7. Qualitative ablation results of the geometry-consistent representation in three representative cases. Each row corresponds to a different case, and the columns show the fixed image, moving image, pre-aligned image, result without the geometry-consistent representation (w/o geometry), and the proposed result, respectively. In the first case, the region highlighted by the red box shows that the w/o-geometry model pushes the lesion boundary outward, producing an anatomically implausible internal deformation, whereas the proposed method better preserves the lesion topology. In the second case, the w/o-geometry model introduces unnecessary stretching of an intrahepatic vessel and tends to alter its original morphology, while the proposed method preserves the vascular shape more faithfully. In the third case, the lesion near the inferior liver boundary is similarly stretched toward the organ edge by the w/o-geometry model, and an evident unnatural bending is also observed along the upper-right liver boundary. In contrast, the proposed method better preserves both the internal lesion morphology and the anatomical plausibility of the liver boundary.

At the organ level, the Dice score increased moderately from $0.9606 \pm 0.0103$ to $0.9662 \pm 0.0077$. The relatively small gain in organ Dice, compared with the much larger improvements in lesion Dice and TRE, further indicates that organ overlap alone is insufficient to characterize internal registration quality. The proposed method produced larger relative organ volume and surface-area errors, increasing from $0.0393 \pm 0.0293$ to $0.0768 \pm 0.0509$ and from $0.0285 \pm 0.0216$ to $0.0648 \pm 0.0336$, respectively. This does not necessarily indicate inferior alignment, as the variant without geometric features generated a more conservative deformation, whereas the proposed method applied stronger shape adaptation to match the target anatomy. As illustrated in Fig. 7, the latter better preserved lesion and vascular morphology and avoided the implausible internal stretching and boundary bending observed in the w/o-geometry variant. Importantly, this stronger adaptation did not introduce uncontrolled topology violations, as the non-positive Jacobian ratio

decreased from 4.2259% to 0.0038%.

Overall, the geometry-consistent representation substantially improved internal lesion overlap, lesion localization, and topology preservation, while maintaining a high organ Dice score. The increased organ volume and surface-area errors reveal a remaining trade-off between internal correspondence accuracy and global shape preservation, motivating the complementary use of deformation regularization to constrain excessive geometric variation.

# 5. Discussion

## 5.1 Beyond Organ Dice: Internal Correspondence with Limited Annotation Burden

The comparison and ablation results show that whole-organ Dice alone is insufficient to determine whether abdominal deformable registration is anatomically correct. Several comparison models achieved high liver overlap while still producing lesion displacement, vascular stretching, and locally implausible deformation. In practical applications, however, the alignment of internal structures—particularly tumors, vessels, and their spatial relationships—is often more important than agreement of the external organ boundary.

This distinction is clearly demonstrated by the ablation experiment. Introducing the geometry-consistent representation increased organ Dice by only 0.56 percentage points, from 0.9606 to 0.9662, whereas lesion Dice increased by 14.98 percentage points and lesion TRE decreased by 5.97 mm. Thus, two models with similarly high organ-level overlap can differ substantially in their ability to establish reliable internal correspondence. The qualitative examples in Fig. 7 further support this observation: the variant without geometric features introduced lesion stretching, vascular distortion, and unnatural boundary bending, whereas the proposed method better preserved both internal morphology and anatomical continuity.

Directly supervising these internal structures would require extensive lesion- and vessel-level annotations. Such annotations are considerably more labor-intensive than organ masks because lesions vary greatly in size, appearance, and number, while complete vascular annotation requires tracing thin and highly branched structures. Requiring these labels for every training case would therefore substantially increase dataset construction costs and limit the scalability of the registration framework.

The proposed method addresses this practical constraint by improving internal correspondence without using lesion- or vessel-level annotations to supervise registration. Instead, it learns a geometry-consistent representation from more readily available organ-level anatomical information. Lesions are used only for independent evaluation, and the observed improvements in lesion Dice, TRE, and morphology therefore reflect correspondence learned beyond the explicitly supervised organ boundary. The proposed framework consequently provides a practical balance between annotation burden and internal registration accuracy, making it more suitable for real-world medical image registration datasets in which dense annotations of internal structures are rarely available.

## 5.2 Optimization Behavior and Deformation Regularity

The training trajectories shown in Fig. 8 provide further insight into how the different methods balance alignment accuracy and deformation regularity. Panels (a)–(c) show the training loss, smoothness loss, and mean Dice score of the warped segmentations on the validation set, respectively. Panel (d) summarizes the relative change in smoothness loss and the corresponding change in validation Dice over the selected late-stage training intervals. Because the loss formulations and numerical scales differ across methods, the absolute training and smoothness loss values are not directly comparable. We therefore focus on within-method trends when interpreting these losses, while using validation Dice to assess anatomical alignment.

For VoxelMorph, the validation Dice had largely plateaued during the later training stage, whereas the smoothness loss continued to increase, as shown in Fig. 8(b–c). Over the analyzed interval, the smoothness loss increased by 19.15%, while the mean warped Dice on the validation set improved by only 0.14 percentage points. TransMorph exhibited a similar tendency: a 58.53% increase in smoothness loss was accompanied by a Dice improvement of only 0.76 percentage points. These late-stage changes are summarized in Fig. 8(d), where both baseline models lie on the positive side of the smoothness-loss axis but achieve only limited gains in validation Dice. This pattern indicates diminishing returns, with additional improvements in organ overlap being associated with greater spatial variation in the predicted deformation.

The proposed method showed a different optimization pattern. Its training loss decreased consistently, with an overall relative reduction of 71.40%, while the validation Dice increased from 0.8678 to 0.9610, as shown in Fig. 8(a,c). More importantly, after the smoothness loss reached its maximum, it decreased by 6.25%, whereas the validation Dice continued to improve from 0.9447 to 0.9610. As highlighted in Fig. 8(d), the proposed method is the only model that achieved a further improvement in validation Dice while simultaneously reducing the smoothness loss. Therefore, its late-stage improvement in registration accuracy did not rely on progressively increasing deformation irregularity.

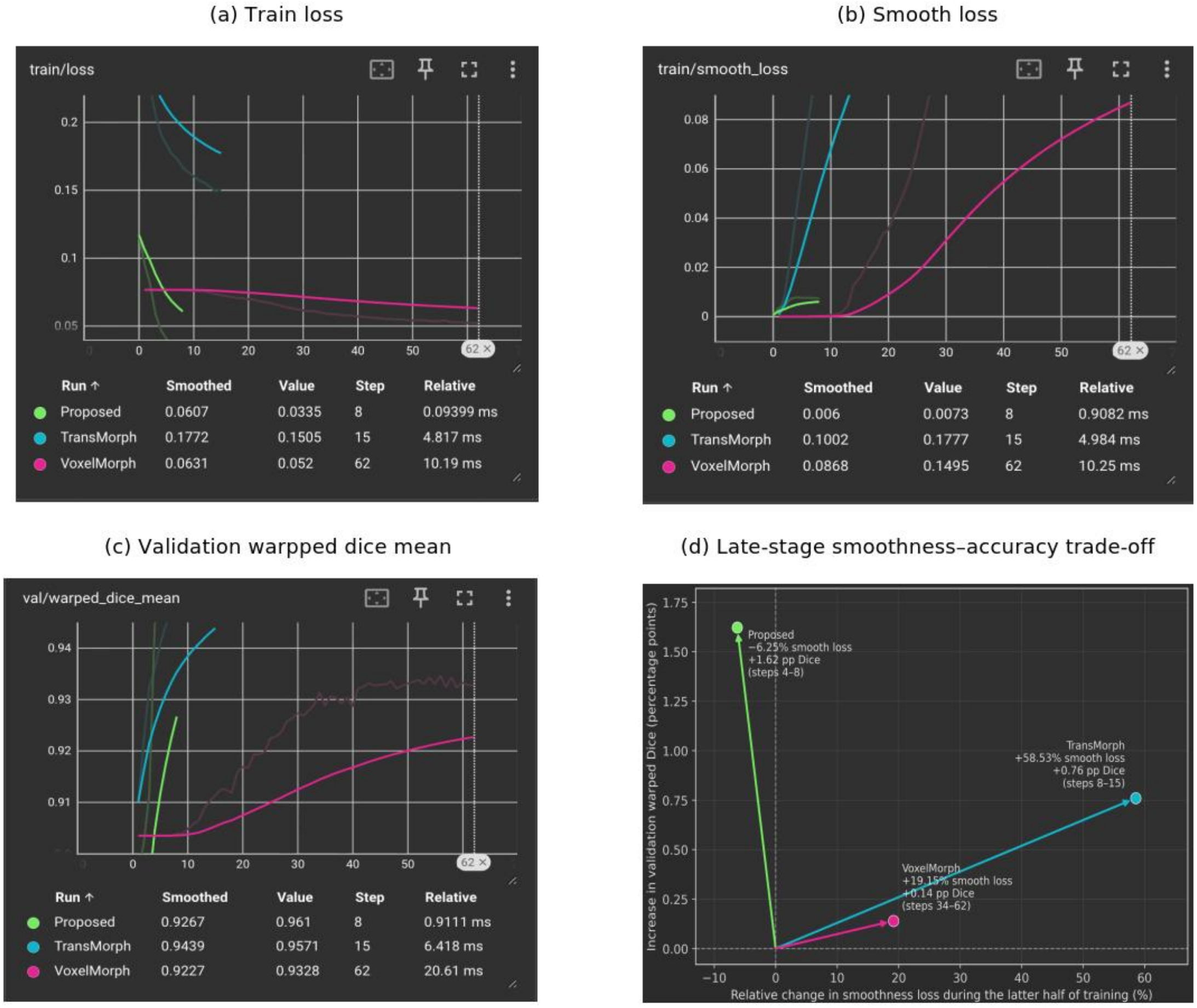

Fig. 8. Training and optimization dynamics of VoxelMorph, TransMorph, and the proposed method. Panels (a)–(c) show the training loss, smoothness loss, and mean warped Dice on the validation set, respectively. Panel (d) summarizes the changes during the latter half of each recorded training trajectory, with the relative change in smoothness loss shown on the horizontal axis and the corresponding increase in validation warped Dice shown on the vertical axis. The proposed method, TransMorph, and VoxelMorph are shown in green, blue, and red, respectively.

These optimization dynamics are consistent with the findings of the comparison and ablation experiments. The geometry-consistent representation appears to guide the network toward more reliable anatomical correspondence, rather than improving organ overlap through progressively greater spatial variation in the deformation field. This interpretation is further supported by the markedly lower proportion of non-positive Jacobian determinants produced by the proposed method.

## 5.3 Computational Characteristics and Deployment Considerations

The experimental workstation was equipped with four NVIDIA H200 GPUs, 512 GB of system memory, and an Intel Xeon Platinum 8480+ CPU. Table 7 summarizes the model complexity and practical inference characteristics of the three methods, and Fig. 9 provides a visualization of the trade-off among model size, GPU memory consumption, and inference time.

Table 7. VoxelMorph and TransMorph used a fixed input size of $224 \times 160 \times 192$, whereas the proposed method used case-dependent ROIs.Therefore, the reported computational characteristics reflect the practical inference settings rather than a strictly input-size-controlled comparison.

| Method | Parameters | FP32 weights | FP16 weights | Median peak GPU memory | Median inference time |
| --- | --- | --- | --- | --- | --- |
| VoxelMorph | 0.301M | 1.15 MiB | 0.575 MiB | 4.03GB | **30.50 ms** |
| TransMorph | 46.77M | 178.42 MiB | 89.21 MiB | 5.73GiB | 84.29 ms |
| Proposed | 26.58M | 101.38 MiB | 50.69 MiB | **1.84GiB** | 1.34s |

The proposed model contains 26.58 million parameters, with FP32 and FP16 weight storage requirements of 101.38 and 50.69 MB, respectively. Its parameter count is 43.2% lower than that of TransMorph, indicating that the improvements in registration accuracy and deformation regularity were not obtained simply by increasing model capacity. However, it remains substantially larger than the highly compact VoxelMorph and should therefore be regarded as a medium-sized registration model.

As shown in Fig. 9, the proposed method occupies a lower-memory but higher-latency region of the computational space. Its median peak allocated GPU memory was 1.84GB, compared with 4.03GB for VoxelMorph and 5.73GB for TransMorph. The median end-to-end inference time of the proposed framework was 1.334 s, whereas VoxelMorph and TransMorph required 30.50 and 84.29 ms, respectively. Within the proposed pipeline, geometry-consistent feature extraction required only 55.06ms, coarse registration required 174.70 ms, and deformable registration required 1.096 s. Geometry-consistent feature extraction therefore accounted for approximately 4.1% of the total inference time, while the deformable registration stage accounted for approximately 82.2%. These results indicate that the geometric representation introduces only a limited computational overhead, whereas high-resolution deformable registration remains the dominant source of inference latency.

These results should be interpreted in the context of the different inference configurations. VoxelMorph and TransMorph processed a fixed input volume of $224 \times 160 \times 192$, whereas the proposed method operated on case-dependent ROIs and included geometry-consistent feature extraction, coarse registration, and deformable registration. Consequently, the reported measurements represent the practical computational requirements of the respective pipelines rather than a strictly input-size-controlled efficiency comparison. Notably, despite the additional processing stages and case-dependent high-resolution ROIs, the proposed framework exhibited a lower median peak GPU memory requirement than both VoxelMorph and TransMorph.

Overall, the proposed framework achieves a favorable computational profile while preserving the deformation-quality advantages demonstrated in the preceding experiments. Although its end-to-end inference time remains higher than those of VoxelMorph and TransMorph, the current implementation reduces the computational burden of both coarse and deformable registration, resulting in a median total inference time of approximately 1.33 s. The geometry-consistent representation itself contributes only a small fraction of the overall computational cost, as quantified in Fig. 10. More importantly, this module suppresses unnecessary deformations within the organs and better preserves the intrinsic topology of internal anatomical structures, where conventional intensity-driven registration may produce locally plausible but anatomically unreasonable displacements. These improvements are particularly important for internal lesions and anatomical regions that are weakly constrained by organ-boundary alignment. In addition, the geometry and registration networks trained on the in-house liver dataset could be directly transferred to multiple Learn2Reg organs without additional retraining, indicating favorable cross-organ transferability of the learned geometric representation.

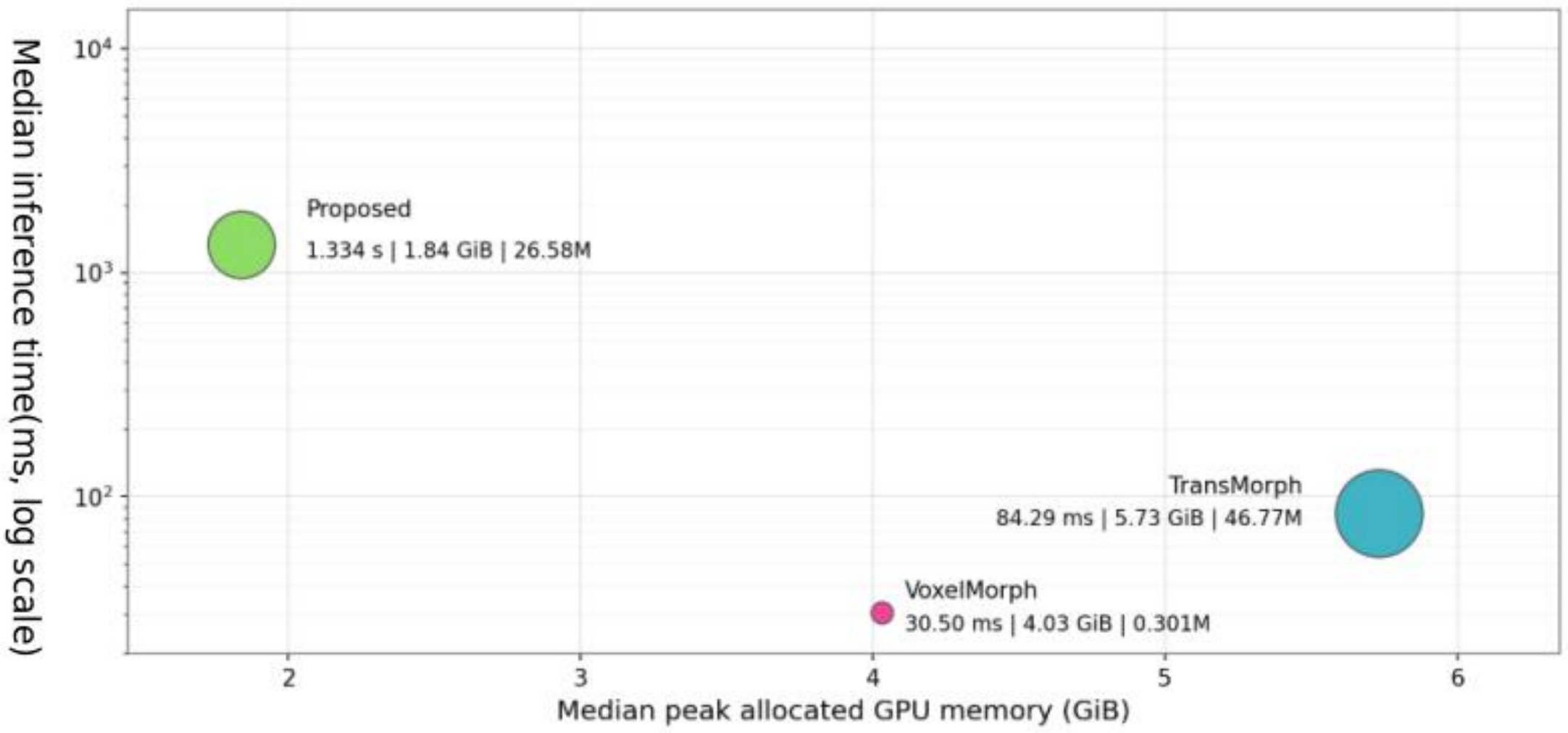

Fig. 9. Practical computational characteristics of VoxelMorph, TransMorph, and the proposed method. The horizontal axis represents median peak allocated GPU memory, and the vertical axis represents median inference time on a logarithmic scale. Marker size indicates the number of trainable parameters. VoxelMorph, TransMorph, and the proposed method are shown in magenta, cyan, and green, respectively.

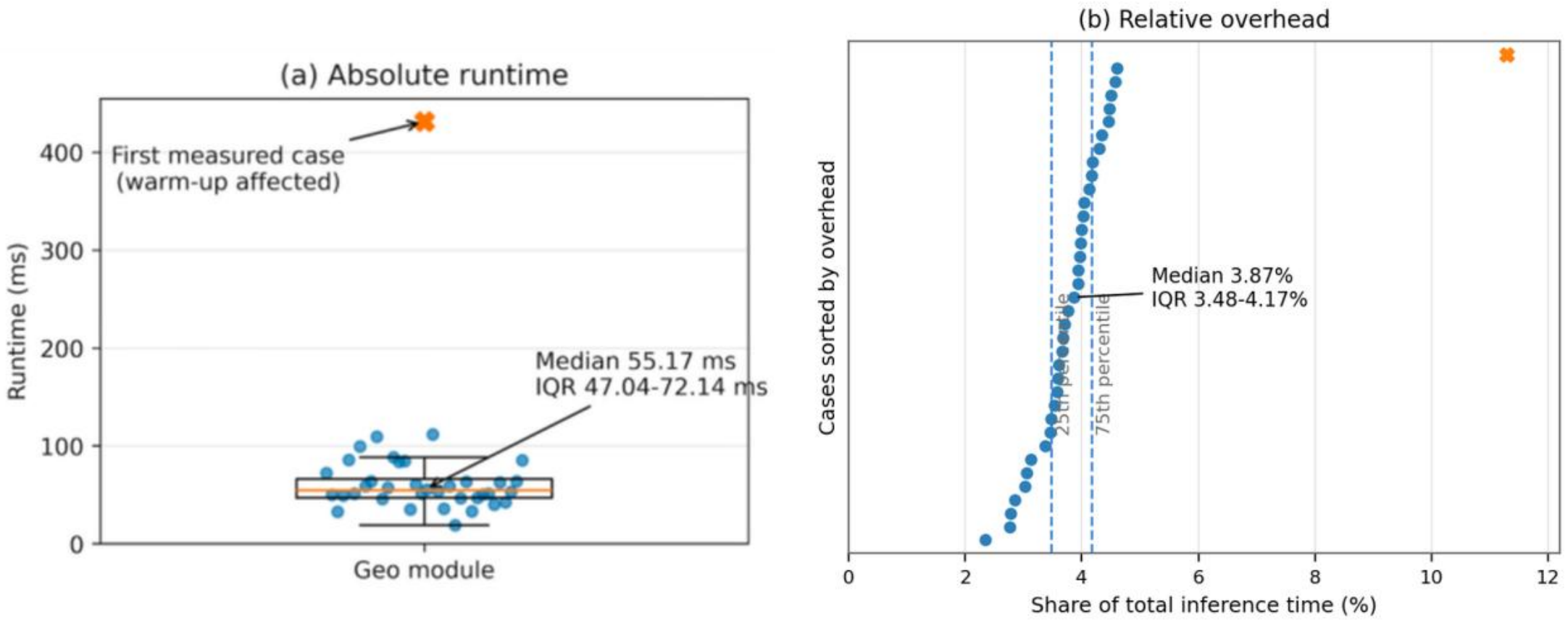

Fig. 10. Computational overhead of the geometry-consistent representation module. (a) Distribution of the Geo feature-extraction time over 37 test image pairs. (b) Per-case Geo extraction time as a percentage of the total inference time. The first measured pair, which was affected by one-time GPU warm-up, is retained and marked separately. The Geo module required a median of 55.17 ms, with an interquartile range (IQR; 25th–75th percentiles) of 47.04–72.14 ms, corresponding to a median of 3.87% of the total inference time, with an IQR of 3.48%–4.17%.

## 5.4 Limitations and Future Work

Several limitations of the present study should be acknowledged. First, dense ground-truth correspondences are unavailable for inter-modal abdominal registration. Although the CT and MR images were acquired from the same patients, they were obtained at different time points. Consequently, differences in respiratory state, organ filling, disease progression, and treatment response may represent genuine anatomical changes that cannot be fully explained by a spatial deformation. We therefore evaluated registration performance using a combination of organ overlap, internal-lesion correspondence, and deformation-field regularity. Although this evaluation provides more information than organ-level Dice alone, lesions constitute sparse and heterogeneous internal references and cannot fully characterize dense voxel-wise correspondence. Future studies could incorporate expert-annotated anatomical landmarks, controlled digital or physical phantoms, and prospectively acquired short-interval image pairs to provide more direct correspondence supervision and evaluation.

Second, the proposed framework still relies on segmentation-derived probability maps and organ-centered ROIs as structural priors. These priors are used to constrain the search space rather than as dense correspondence labels, which reduces the dependence on exact segmentation boundaries.

Nevertheless, substantial segmentation errors or incomplete ROI coverage may affect the estimated rigid initialization and subsequently propagate to the deformable refinement stage. In addition, the segmentation, geometry-consistent representation, and registration components are currently trained in separate stages. This modular strategy improves training stability and interpretability, but increases pipeline complexity and may limit joint adaptation among the individual components. Future work will investigate uncertainty-aware structural priors and joint or alternating optimization strategies that retain the stability of the current framework while reducing error propagation between stages.

Third, the high-resolution deformable refinement remains the primary computational bottleneck. As discussed in Section 5.3, the geometry-consistent representation itself introduces negligible additional overhead, whereas the runtime of the complete framework is dominated by high-resolution deformation estimation and varies with the case-dependent ROI size. The present implementation is therefore more suitable for accuracy-oriented offline or near-line applications than for strict real-time registration. Potential improvements include adaptive-resolution processing, coarse-to-fine residual updates, region-selective refinement, and more efficient numerical integration of the deformation field.

Finally, although the geometry and registration networks trained on the in-house liver dataset were successfully transferred to multiple abdominal organs in the Learn2Reg dataset without additional retraining, this experiment does not establish universal generalizability. Further validation is required across institutions, scanners, acquisition protocols, anatomical regions, and modality combinations. A particularly important future direction is to replace the explicit separation between rigid pre-alignment and residual deformable registration with a unified transformation model. Both global pose differences and local anatomical deformation could be represented within a common admissible transformation space and updated through transformation composition rather than independent rigid-parameter estimation and additive displacement prediction. Such a formulation may enable a more coherent end-to-end solver while preserving the geometric and topological constraints emphasized in the present framework. Future work will also investigate uncertainty estimation to distinguish registration error from intrinsically ambiguous or non-corresponding anatomical changes.

# 6. Funding

This work was supported by the Shanghai Municipal Health Commission Health Industry Clinical Research Project (Grant No. 202340212); the Shanghai Science and Technology Committee Innovative Drug and Medical Apparatus Project (Grant No. 24SF1903903); the Pudong New District Health Committee Joint

Clinical Research Project (Grant No. PW2024D-01); and the Shanghai East Hospital Talent Project (Grant No. DRFC2023015).

# 7. References

[1] P. Viola and W. M. Wells III, “Alignment by maximization of mutual information,” International Journal of Computer Vision, vol. 24, no. 2, pp. 137–154, 1997.

[2] D. Rueckert, L. I. Sonoda, C. Hayes, D. L. G. Hill, M. O. Leach, and D. J. Hawkes, “Nonrigid registration using free-form deformations: Application to breast MR images,” IEEE Transactions on Medical Imaging, vol. 18, no. 8, pp. 712–721, 1999.

[3] J.-P. Thirion, “Image matching as a diffusion process: An analogy with Maxwell’s demons,” Medical Image Analysis, vol. 2, no. 3, pp. 243–260, 1998.

[4] M. F. Beg, M. I. Miller, A. Trouvé, and L. Younes, “Computing large deformation metric mappings via geodesic flows of diffeomorphisms,” International Journal of Computer Vision, vol. 61, no. 2, pp. 139–157, 2005.

[5] B. B. Avants, C. L. Epstein, M. Grossman, and J. C. Gee, “Symmetric diffeomorphic image registration with cross-correlation: Evaluating automated labeling of elderly and neurodegenerative brain,” Medical Image Analysis, vol. 12, no. 1, pp. 26–41, 2008.

[6] M. P. Heinrich, M. Jenkinson, M. Bhushan, T. Matin, F. V. Gleeson, M. Brady, and J. A. Schnabel, “MIND: Modality independent neighbourhood descriptor for multi-modal deformable registration,” Medical Image Analysis, vol. 16, no. 7, pp. 1423–1435, 2012.

[7] G. Balakrishnan, A. Zhao, M. R. Sabuncu, J. Guttag, and A. V. Dalca, “VoxelMorph: A learning framework for deformable medical image registration,” IEEE Transactions on Medical Imaging, vol. 38, no. 8, pp. 1788–1800, 2019.

[8] A. V. Dalca, G. Balakrishnan, J. Guttag, and M. R. Sabuncu, “Unsupervised learning of probabilistic diffeomorphic registration for images and surfaces,” Medical Image Analysis, vol. 57, pp. 226–236, 2019.

[9] J. Chen, E. C. Frey, Y. He, W. P. Segars, Y. Li, and Y. Du, “TransMorph: Transformer for unsupervised medical image registration,” Medical Image Analysis, vol. 82, Article 102615, 2022.

[10] T. Guo, Y. Wang, S. Shu, D. Chen, Z. Tang, C. Meng, and X. Bai, “MambaMorph: A Mamba-based framework for medical MR-CT deformable registration,” arXiv preprint arXiv:2401.13934, 2024.

[11] Z. Wang, J.-Q. Zheng, C. Ma, and T. Guo, “VMambaMorph: A multi-modality deformable image registration framework based on visual state space model

with cross-scan module,” arXiv preprint arXiv:2404.05105, 2024.

[12] M. Caron, H. Touvron, I. Misra, H. Jégou, J. Mairal, P. Bojanowski, and A. Joulin, “Emerging properties in self-supervised vision transformers,” in Proceedings of the IEEE/CVF International Conference on Computer Vision, 2021, pp. 9650–9660.

[13] M. Oquab, T. Darcet, T. Moutakanni, H. Vo, M. Szafraniec, V. Khalidov, P. Fernandez, D. Haziza, F. Massa, A. El-Nouby, et al., “DINOv2: Learning robust visual features without supervision,” Transactions on Machine Learning Research, 2024.

[14] X. Song, X. Xu, and P. Yan, “General purpose image encoder DINOv2 for medical image registration,” in Medical Image Computing and Computer Assisted Intervention – MICCAI, 2024.

[15] L. Tian, H. Greer, R. Kwitt, F.-X. Vialard, R. San José Estépar, S. Bouix, R. Rushmore, and M. Niethammer, “uniGradICON: A foundation model for medical image registration,” in Medical Image Computing and Computer Assisted Intervention – MICCAI, 2024.

[16] F. Zhang, Y. He, Q. Liu, Y. Wang, X. Chen, and H. Zhang, “FMIR: A foundation model-based image registration framework for robust image registration,” arXiv preprint arXiv:2601.17529, 2026.

[17] B. Wang, R. Li, C. Chen, and X. Chen, “Search-MIND: Training-free multi-modal medical image registration,” arXiv preprint arXiv:2604.09743, 2026.

[18] H. Greer, L. Tian, F.-X. Vialard, R. Kwitt, R. San José Estépar, and M. Niethammer, “CARL: A framework for equivariant image registration,” in Proceedings of the IEEE/CVF Conference on Computer Vision and Pattern Recognition, 2025.

[19] M. Cuturi, “Sinkhorn distances: Lightspeed computation of optimal transport,” in Advances in Neural Information Processing Systems, 2013.

[20] M. Agueh and G. Carlier, “Barycenters in the Wasserstein space,” SIAM Journal on Mathematical Analysis, vol. 43, no. 2, pp. 904–924, 2011.

[21] G. Peyré and M. Cuturi, “Computational optimal transport,” Foundations and Trends in Machine Learning, vol. 11, no. 5–6, pp. 355–607, 2019.

[22] D. Mukherjee, A. Guha, J. Solomon, Y. Sun, and M. Yurochkin, “Outlier-robust optimal transport,” in Proceedings of the International Conference on Machine Learning, 2021.

[23] Z. Shen, J. Feydy, P. Liu, A. H. Curiale, R. San José Estépar, R. San José Estépar, M. Niethammer, and M. R. Sabuncu, “Accurate point cloud registration with robust optimal transport,” in Advances in Neural Information Processing

Systems, 2021.